\documentclass[times, twocolumn]{aastex701}
\usepackage{natbib}
\usepackage{graphicx}
\usepackage{multirow}
\usepackage{amsbsy}
\usepackage{amsmath}
\usepackage{mathrsfs}
\usepackage{hyperref}
\usepackage{comment}
\usepackage{booktabs}
\usepackage{bm}
\hypersetup{ colorlinks = true, urlcolor = black, linkcolor=black, citecolor=black
}
\def\spherex{{\sc SPHEREx}}

\newcommand{\p}{\phantom}

\def\aap{Astr. \& Astroph.}

\def\apjl{Astrophys.\ J.\ Lett.}
\def\apjs{Astrophys.\ J.\ Suppl.}

\newcommand{\tiltbound}{$0.1$--$0.5\%$}  % per-band spread of the band-median overlapping-zodiacal-light tilt between pair subsets (Section onsky_tilt)
\newcommand{\tiltboundtxt}{$0.1$ to $0.5\%$}
\newcommand{\FDNOISE}{$0.11$--$0.30\%$}                % realistic input with noise, range over bands
\newcommand{\FDNOISEtxt}{$0.11$ to $0.30\%$}
\newcommand{\FDNOISEDARKtxt}{$1.7$ to $2.3\times10^{-3}\,\es$}
\newcommand{\FDNa}{0.11}\newcommand{\FDNb}{0.11}\newcommand{\FDNc}{0.15}\newcommand{\FDNd}{0.20}\newcommand{\FDNe}{0.30}\newcommand{\FDNf}{0.26}

\newcommand{\mjysr}{\mathrm{MJy\,sr^{-1}}}
\newcommand{\es}{\mathrm{e^-\,s^{-1}}}
\submitjournal{ApJS}
\shorttitle{Zodiacal-Light-Based Flatfield and Dark Current Calibration for SPHEREx}
\shortauthors{Hui et al.}

\begin{document}

\title{Zodiacal-Light-Based Flatfield and Dark Current Calibration for SPHEREx}
% ---- begin authors.tex (merged for AAS submission) ----
\newcommand{\affilcaltech}{\affiliation{Department of Physics, California Institute of Technology, 1200 E. California Boulevard, Pasadena, CA 91125, USA}}
\newcommand{\affiljpl}{\affiliation{Jet Propulsion Laboratory, California Institute of Technology, 4800 Oak Grove Drive, Pasadena, CA 91109, USA}}
\newcommand{\affilkasi}{\affiliation{Korea Astronomy and Space Science Institute (KASI), 776 Daedeok-daero, Yuseong-gu, Daejeon 34055, Republic of Korea}}
\newcommand{\affilipac}{\affiliation{IPAC, California Institute of Technology, MC 100-22, 1200 E California Blvd Pasadena, CA 91125, USA}}

\correspondingauthor{Howard Hui}
\email{hhui@caltech.edu}

\author[0000-0001-5812-1903]{Howard Hui}
\email{hhui@caltech.edu}
\affilcaltech
\affiljpl

\author[0000-0002-5710-5212]{James~J.~Bock}%
\affilcaltech
\affiljpl
\email{jjb@astro.caltech.edu}%

\author[0000-0002-4650-8518]{Brendan~P.~Crill}%
\affiljpl
\affilcaltech
\email{bcrill@jpl.nasa.gov}%

\author[0009-0002-0098-6183]{C.~Darren~Dowell}%
\affiljpl
\affilcaltech
\email{charles.d.dowell@jpl.nasa.gov}%

\author[0000-0001-5382-6138]{Daniel~C.~Masters}%
\affilipac
\email{dmasters@ipac.caltech.edu}

\author[0000-0002-5713-3803]{Christina~Nelson}%
\affilipac
\email{tinan@caltech.edu}%

\author[0000-0001-6069-5383]{Abby E. Williams}
\affiliation{Department of Physics, University of Chicago, Chicago, IL 60637, USA}
\affilcaltech
\email{abbywilliams@uchicago.edu}

\author[0000-0001-9674-1564]{Rachel~Akeson}%
\affilipac%
\email{rla@ipac.caltech.edu}%

\author[0000-0002-3993-0745]{Matthew~L.~N.~Ashby}%
\affiliation{Center for Astrophysics $|$ Harvard \& Smithsonian, Optical and Infrared Astronomy Division, Cambridge, MA 02138, USA}%
\email{mashby@cfa.harvard.edu}%

\author[0000-0002-2618-1124]{Yoonsoo~P.~Bach}%
\affilkasi%
\email{ysbach93@gmail.com}%

\author[0000-0001-5929-4187]{Tzu-Ching~Chang}%
\affiljpl
\affilcaltech
\email{tzu@caltech.edu}%

\author[0009-0000-3415-2203]{Shuang-Shuang~Chen}%
\affilcaltech
\email{schen6@caltech.edu}%

\author[0000-0002-3892-0190]{Asantha~Cooray}%
\affiliation{Department of Physics \& Astronomy, University of California Irvine, Irvine CA 92697, USA}%
\email{acooray@uci.edu}%

\author[0000-0002-7471-719X]{Ari~J.~Cukierman}%
\affilcaltech
\email{ajcukier@caltech.edu}%

\author[0000-0001-7432-2932]{Olivier~Dor\'{e}}
\email{olivier.dore@caltech.edu }
\affiljpl
\affilcaltech

\author[0000-0002-9382-9832]{Andreas~L.~Faisst}%
\affilipac%
\email{afaisst@caltech.edu}%

\author[0000-0002-9330-8738]{Richard~M.~Feder}
\affiliation{University of California at Berkeley, Berkeley, CA 94720, USA}
\email{rmfeder@berkeley.edu}

\author[0000-0002-2770-808X]{Woong-Seob~Jeong}%
\affilkasi%
\email{jeongws@kasi.re.kr}%

\author[0000-0003-3574-1784]{Young-Soo~Jo}%
\affilkasi
\email{stspeak@kasi.re.kr}%

\author[0000-0002-3470-2954]{Jae~Hwan~Kang}%
\affilcaltech%
\email{jkang7@caltech.edu}%

\author[0009-0003-8869-3365]{Phil~M.~Korngut}
\email{pkorngut@caltech.edu}
\affilcaltech
\affiljpl

\author[0000-0002-9548-1526]{Carey~M.~Lisse}%
\affiliation{Johns Hopkins University, Applied Physics Laboratory, Laurel, MD 20723, USA}%
\email{carey.lisse@jhuapl.edu}%

\author[0000-0001-9368-3186]{Chi~Nguyen}
\email{chnguyen@caltech.edu}
\affilcaltech

\author[0009-0005-9787-5034]{Hien~Nguyen}
\email{hnguyen@caltech.edu}
\affilcaltech
\affiliation{University of Science, Viet Nam National University Ho Chi Minh City, 227 Nguyen Van Cu, Ho Chi Minh City, Vietnam 700000}

\author[0000-0002-5756-5964]{Kazuma~Noda}%
\affiliation{School of Physics and Astronomy, Rochester Institute of Technology, 1 Lomb Memorial Dr., Rochester, NY 14623, USA}%
\email{kn6734@rit.edu}

\author[0000-0001-9937-8270]{Jeonghyun~Pyo}%
\affilkasi%
\email{jhpyo@kasi.re.kr}%

\author[0000-0003-1841-2241]{Volker~Tolls}%
\affiliation{Center for Astrophysics $|$ Harvard \& Smithsonian, Optical and Infrared Astronomy Division, Cambridge, MA 02138, USA}%
\email{vtolls@cfa.harvard.edu}%

\author[0009-0005-2265-2506]{Ryan~Wills}%
\affiliation{School of Physics and Astronomy, Rochester Institute of Technology, 1 Lomb Memorial Dr., Rochester, NY 14623, USA}%
\email{raw3549@rit.edu}

\author[0000-0003-3078-2763]{Yujin~Yang}%
\affilkasi%
\email{yyang@kasi.re.kr}%

\author[0000-0001-8253-1451]{Michael~Zemcov}%
\affiliation{School of Physics and Astronomy, Rochester Institute of Technology, 1 Lomb Memorial Dr., Rochester, NY 14623, USA}%
\affiljpl%
\email{mbzsps@rit.edu}
% ---- end authors.tex ----

\begin{abstract}
We present a novel method that obtains the relative flatfield and dark current of the SPHEREx detectors from 13 months of flight data.
They are the slope and intercept of a per-pixel regression of the source-masked signal against the smooth zodiacal brightness of each exposure.
The method needs no dithering, repeated stellar observations, or sky model, and works on a spectral imager whose wavelength changes across the array.
Interleaved halves of the data, simulations with a known input, and splits by epoch, geometry, and sky position give the statistical, systematic, and sky-dependent errors, respectively.
Flatfields from thirteen 30-day periods limit a linear drift to $0.06$ to $0.15\%$ per year on $64$ pixel scales.
Because the survey keeps the Sun on one side of each array, the per-exposure fit of the zodiacal gradient leaves a smooth left--right gain tilt.
We correct this tilt to $0.02$ to $0.14\%$ rms with overlapping zodiacal light observations and check it with stellar photometry.
Including the tilt uncertainty, the flatfield error is $0.13$ to $0.28\%$ per pixel, below the $1\%$ required for SPHEREx galaxy photometry, and about $0.1\%$ of it is systematic.
After averaging $256$ pixel ($26'$) boxes, almost all the uncertainty is systematic, from the tilt, sky-dependent, and estimator errors.
The dark current is measured relative to the mean of each wavelength bin, taken from preflight laboratory measurements.
It agrees in general with these measurements, with a per-pixel error of $1.8$ to $2.7\times10^{-3}\,\es$.
\end{abstract}


\section{Introduction}
\label{sec:intro}

The Spectro-Photometer for the History of the Universe, Epoch of Reionization and Ices Explorer (SPHEREx) is a NASA Medium Explorer satellite launched in March 2025 that is performing an all-sky spectral survey from $0.75$ to $5~\mu$m \citep{Bock2025}.
With six H2RG arrays behind linear variable filters (LVFs) \citep{Hui2026, Korngut2026}, it obtains a spectrum in $102$ channels at a resolving power $R$ of $35$ to $130$ for every position on the sky every six months.
Its core science targets the physics of inflation, the history of galaxy formation, and the origin of water and biogenic ices in the Milky Way, through measurements of the large-scale distribution of galaxies, the extragalactic background light (EBL), and ice absorption in the spectra of background stars \citep{Dore2014, Melnick2026}.

Errors in the gain of each pixel are an important factor in the precision of these measurements.
The requirement for the galaxy photometry of the cosmology survey is a combined error of $0.7\%$ ($1\sigma$) per object for the flatfield and the point spread function \citep{Bock2025}.
For the flatfield, the error allocation is about $1\%$ per pixel, because each object is observed four times and each observation sums many pixels.
For EBL, a flatfield error on the bright zodiacal light leaves a pattern in the mosaicked deep-field maps.
This pattern is expected to be small after filtering and mosaicking \citep{Cukierman2026}.
This systematic error will need to be propagated through the full EBL pipeline to understand its impact, which is currently being studied.
The mission requirement for the dark current is subtraction to better than $20\%$ accuracy, which originates from the auto power spectrum in the EBL analysis.

In this paper, we derive the flatfield and dark current from the in-flight survey exposures, and estimate their errors per pixel and by spatial scale.
The latter shows the large-scale spatial error in each exposure before the maps are mosaicked, which can serve as an upper limit on the error at those scales.

A ground-based flatfield would require spatially flat illumination over the full $3.5^\circ\times11.3^\circ$ SPHEREx field of view (FOV) and entire spectral coverage, while the Winston cone used in the ground spectral calibration illuminated the field to only about $80\%$ uniformity \citep{Hui2024, Hui2026}.
Every in-flight SPHEREx exposure, however, contains bright zodiacal light, which dominates the diffuse near-infrared sky and is spatially smooth on the scale of the FOV \citep{Leinert1998, Kelsall1998}.
Its brightness and gradient change from exposure to exposure with solar elongation, ecliptic latitude, and the position of the Earth in its orbit.
A per-pixel regression over many masked exposures picks out the pixel-to-pixel gain variation, which stays fixed on the detector.
This regression gives the full pixel-to-pixel relative gain, provided contaminant structure averages down, and the absolute photometric gain comes from a separate calibration that also uses in-flight data \citep{Ashby2026}.

Other instruments have derived their in-flight flatfields in at least three ways.
These are least-squares self-calibration from numerous dithered observations of the same region, repeated measurements of the same stars, and averages of a few independent sky fields.
Least-squares self-calibration solves for the detector response and the sky simultaneously from redundant dithered observations \citep{Kuhn1991, Fixsen2000, Arendt2000}.
The same principle set the flatfield of the deep Spitzer Infrared Array Camera (IRAC) fields used for background fluctuation work \citep{Arendt2010}.
Survey ubercalibration solves for the relative throughput across the focal plane and time from repeated measurements of the same stars \citep{Padmanabhan2008, Schlafly2012, Burke2018, Holmes2012}.
The wide-field imagers of the Cosmic Infrared Background Experiment (CIBER) determined their in-flight flatfield by averaging a handful of independent sky fields from a sounding rocket flight, with a laboratory integrating sphere measurement as a check \citep{Bock2013}.
For the fluctuation analysis of the fourth CIBER flight, \citet{Feder2025} corrected the additive and multiplicative biases that flatfield errors leave in the pseudopower spectrum.

The method described in this paper needs neither dithered views of the same sky, nor repeated observations of the same stars, nor a model of the sky.
Each exposure is its own reference through its smooth brightness, and the change of the zodiacal light over the survey gives the regression its range of brightness.
The slope and intercept of that regression give the flatfield and the dark current of each pixel together, and the method works on a spectral imager whose wavelength changes across the array.
The SPHEREx survey always observes near $90^\circ$ solar elongation and keeps the Sun on the same side of each of the six arrays.
The component of the zodiacal gradient along the direction to the Sun then has the same sign in every exposure and does not average down.
The per-exposure fit that removes it also removes a smooth left--right gain tilt of the detector.
This tilt is a linear change of the gain along the rows, in the spatial direction.
In a final step, that tilt is measured from the zodiacal light where neighboring exposures overlap (Section~\ref{sec:onsky_tilt}) and checked with photometry (Section~\ref{sec:abscal_check}).
The same limitation and the same measurement apply to any survey that observes with the Sun on one side of its detector.

The pipeline presented here estimates the relative flatfield and the dark current of each band from all-sky zodiacal light.
Section~\ref{sec:pipeline} gives its design and mathematical formulation.
Section~\ref{sec:validation} validates the algorithm with simulated sky exposures that carry a known flatfield and dark current.
Section~\ref{sec:onsky} presents the on-sky products, their statistical error, stability in time, jackknife tests, the left--right tilt correction, and the error budget, and Section~\ref{sec:conclusion} gives the conclusions.

SPHEREx Data Release~1 (DR1; \citealt{Akeson2026}) is a reprocessing of the first year of SPHEREx data.
It uses an earlier version of the flatfield and dark current.
Its main differences from the version described here are fewer exposures and no left--right tilt correction (Section~\ref{sec:onsky_tilt}).
The version described here will be used in a later data release.
It will be distributed with the other SPHEREx data products at the NASA/IPAC Infrared Science Archive (IRSA), which keeps every version of the calibration products.
The edition of the SPHEREx Explanatory Supplement for each data release \citep[e.g.,][]{AkesonES2026} describes the changes between versions.

\section{Pipeline}
\label{sec:pipeline}

This section describes the flatfield pipeline, starting with its inputs, outputs, and exposure selection (Sections~\ref{sec:inputs} to~\ref{sec:input_images}).
Sections~\ref{sec:signal_model} to~\ref{sec:elongation} give the signal model and the corrections for airglow, dark current, and the zodiacal gradient.
Sections~\ref{sec:spectrum_filter} to~\ref{sec:streaming} describe the spectral filtering, the flatfield estimation, and the running sum slope fit.

\subsection{Inputs}
\label{sec:inputs}

The six SPHEREx H2RG detector arrays each sit behind an LVF and together cover $0.75$ to $5~\mu$m.
The central wavelength varies smoothly across the $2040 \times 2040$ pixels, mainly along one detector axis (spectral direction) \citep{Hui2026}.
Along the perpendicular spatial direction it changes slowly, and a line of constant wavelength bows by $55$ to $67$ rows between the center and the edges of the array.
A single exposure samples nearly the full spatial width at every wavelength in its band.
The pipeline groups pixels by their wavelength $\lambda_{ij}$.
All maps in this paper use the column order of the Level~2 images.
In Bands~4 to~6 this order is reversed relative to the detector readout, and in every band the left edge (column~0) faces the Sun.

The primary inputs are individual sky exposures in instrument units of $\es$, written $S_{ij,m}$ for pixel $ij$ of exposure $m$.
They are converted from analog to digital units (ADU) with the conversion gain of the readout electronics.
The four outermost rows and columns of reference pixels correct drifts of the readout offset \citep{Nguyen2025}.
Bright sources, known bad pixels, and other per-pixel condition flags are masked.
The remainder is diffuse sky background, dark current $D_{ij}$, and photon and read noise.
Two further inputs are the central wavelength $\lambda_{ij}$ of each pixel and the wavelength dependent gain.
The zodiacal light alone cannot separate this gain from the sky spectrum, so the gain comes from photometry of a set of standard calibration stars \citep{Ashby2026}.

\subsection{Outputs}
\label{sec:outputs}

The primary output is an absolute flatfield $G_{ij,k}$ for each pixel $ij$ in spectral bin $k$, in units of $\es\,(\mjysr)^{-1}$.
The flatfield converts exposures to surface brightness through
\begin{equation}
S^\mathrm{corr}_{ij,m} = \frac{S_{ij,m} - D_{ij}}{G_{ij,k}}.
\label{eq:apply_ff}
\end{equation}
The pipeline divides each band into $N_k=510$ wavelength bins of equal width (Table~\ref{tab:rec_pars}) and solves the flatfield separately in each.
The index $k$ denotes one of these fine wavelength bins.
Each pixel falls in the bin that contains its wavelength $\lambda_{ij}$, which is the band center of that pixel from the spectral calibration \citep{Hui2026}.

The absolute flatfield $G_{ij,k}$ decomposes into a one-dimensional gain function $R_k$ and a dimensionless relative flatfield $f_{ij,k}$,
\begin{equation}
G_{ij,k} = R_k\,f_{ij,k},
\label{eq:abs_FF}
\end{equation}
where $f_{ij,k}$ captures pixel-to-pixel gain variation within bin $k$ and is normalized to unit median in each bin.
The delivered relative flatfield is
\begin{equation}
f_{ij,k} = \frac{f^{\rm reg}_{ij,k}\left[1 + t(\lambda_{ij})\,u_{ij}\right]}{\mathrm{med}_{ij}\left\{f^{\rm reg}_{ij,k}\left[1 + t(\lambda_{ij})\,u_{ij}\right]\right\}},
\label{eq:f_delivered}
\end{equation}
where $f^{\rm reg}_{ij,k}$ is the regression flatfield of Equation~\ref{eq:f}, $t(\lambda)$ the left--right tilt measured in Section~\ref{sec:onsky_tilt}, and $u_{ij}$ the column position relative to the array center in units of the array width, so that $t$ is the edge-to-edge tilt across the array.
The one-dimensional spectral dependence is carried entirely by $R_k$ from the photometric calibration, and we suppress the $k$ index hereafter where unambiguous.
For DR1, the spectral gain calibration \citep{Ashby2026} uses the earlier version of this relative flatfield described in Section~\ref{sec:intro}.

\subsection{Exposure selection}
\label{sec:input_images}

The regression needs sky structure other than the smooth zodiacal light to average down over the exposure set.
The selection removes the exposures whose structure would leave a fixed imprint on the flatfield or dominate the fit.
This is about half of the exposures in Band~1 and about $60\%$ in Bands~2 to~6 (Section~\ref{sec:onsky_selection}).
Faint diffuse Galactic light (DGL) left after source masking falls on different pixels from exposure to exposure and averages down, so only the sky where it is bright, near the Galactic plane and around the Large Magellanic Cloud (LMC), is excluded.
The other criteria remove exposures with many transient or outlying pixels, exposures taken during aurora with airglow lines far above the zodiacal light, and exposures with a corrupted level, a level raised by stray light, or the halo of a bright planet, which the regression would weight heavily.

The selection starts from every all-sky survey exposure of the first year outside the South Atlantic Anomaly (SAA) and downlink passes, $1.6\times10^5$ exposures per band.
Table~\ref{tab:rec_pars} lists every threshold of the flatfield fit, and Section~\ref{sec:onsky_selection} gives the number of exposures each criterion removes.
The Galactic latitude limit, the LMC radius, and the transient pixel limit are inherited from other calibration work and were not varied here.
The ratio clip $\kappa$ was chosen from a test against no clipping (Section~\ref{sec:sim_noise}), and the number of fine wavelength bins was set where the spectral leakage stops falling (Section~\ref{sec:onsky_channels}).
The number of dark current cycles was set where the leakage left between the flatfield and the dark current falls about an order of magnitude below their statistical errors (Section~\ref{sec:onsky_leak}), and the template correction stops when its change falls below a third of its noise (Section~\ref{sec:airglow}).

\begin{table}
\centering
\small
\caption{Parameters of the flatfield estimation module, the same in all six bands except $b_\mathrm{lim}$. Section~\ref{sec:input_images} gives how each value was set.}
\label{tab:rec_pars}
\begin{tabular}{l c}
\toprule
\textbf{Parameter} & \textbf{Value} \\
\midrule
$b_\mathrm{lim}$ (Galactic latitude limit, deg) & 30 (Band~1: 20) \\
$N_\mathrm{ch}$ (spectral channels) & 17 \\
$N_k$ (fine wavelength bins) & 510 \\
$p$ (outlying pixels per exposure, \%) & 0.5 \\
$n_\sigma$ (outlier threshold, $\sigma$) & 3 \\
$\sigma_\mathrm{smooth}$ (spectral smoothing, $\mu$m) & 0.005 \\
$\kappa$ (ratio clip, $\sigma$) & 1.5 \\
dark current cycles & 3 \\
He\,\textsc{i} fit window ($\mu$m) & $|\lambda-1.083|<0.05$ \\
$v_\mathrm{lo}$ (lower level, $\times$ median) & 0.3 \\
$v_\mathrm{hi}$ (upper level, $\times$ median) & 3 \\
auroral correlation coefficient limit & 0.3 \\
LMC exclusion radius (deg) & 12 \\
transient pixels per exposure & $8\times10^4$ \\
coverage cut & $n\geq0.3\,N_{\max}$ \\
\bottomrule
\end{tabular}
\end{table}

An exposure is kept if it lies at absolute Galactic latitude $|b|>b_\mathrm{lim}$, which limits DGL, and outside the exclusion radius around the LMC.
Exposures flagged by the survey planner for an SAA passage or a downlink, and exposures with more transient flagged pixels than the transient pixel limit, are rejected \citep{Bryan2025, Nguyen2026}.
A sigma clipping criterion removes exposures with more than $p$ percent of pixels beyond $n_\sigma$ times the exposure standard deviation from the exposure mean.

Aurora raises the He\,\textsc{i} $1.083\,\mu$m line and the OH Meinel bands well above the zodiacal foreground across the whole array \citep{Hui2026b, Hui2026c}.
The correlation coefficient of each exposure with an auroral template, from the atmospheric fit of the SPHEREx pipeline \citep{AkesonES2026, Hui2026b}, is recorded in the exposure metadata.
Exposures whose correlation coefficient exceeds the auroral limit of Table~\ref{tab:rec_pars} in either of Bands~1 and~2, or whose atmospheric fit has a large $\chi^2$, are excluded from every band, which cuts only the extreme tail of auroral activity.
The airglow He\,\textsc{i} $1.083\,\mu$m line is present in every exposure of Bands~1 and~2, and it is subtracted from each exposure with the template of Section~\ref{sec:airglow} rather than removed by a cut.

The median diffuse level of each exposure is divided by the median over all exposures of its band, and exposures with a ratio below the lower level limit $v_\mathrm{lo}$ or above the upper level limit $v_\mathrm{hi}$ of Table~\ref{tab:rec_pars} are removed.
The lower limit removes corrupted exposures with a near zero level, and the upper limit removes a few exposures per band raised by stray light.
Both limits are far from the median, a factor of ten apart, so that exposures with valid sky, even bright ones, stay in and widen the brightness range of the regression, which improves its precision.
An exposure far from the mean level carries a large weight in the regression, so one exposure with an unmasked planet halo or a corrupted level, among $10^4$ exposures, moves the solution detectably.
The level limits and an explicit list of such exposures were set by tracing a coherent Band~1 feature of the flatfield to the few dozen exposures that produced it (Section~\ref{sec:streaming}).
The explicit list removes on the order of $20$ exposures, identified by their contribution to the fit or by their closeness to Saturn and Jupiter.

Shuttle glow, emitted where the leading surfaces of the observatory strike the residual atmosphere, adds a spatially structured foreground to the long wavelength bands \citep{Hui2026c}.
The survey excludes pointings within $70^\circ$ of the ram direction (direction of orbital motion), where the glow is brightest.
We measure the residual shuttle glow amplitude of the exposures up to 2026 January but apply no cut on it, because flatfields from exposures with high and low shuttle glow amplitude agree within noise per pixel (Section~\ref{sec:onsky_jackknife}).

\subsection{Signal model}
\label{sec:signal_model}

The signal $S_{ij,m}$ in pixel $ij$ of exposure $m$ is modeled as
\begin{eqnarray}
S_{ij,m} &=& G_{ij}\, I_{Z,m}\, Z_k\, P_{Z,ij,m} + G_{ij}\, I_{\mathrm{EBL}} \nonumber\\
&+& G_{ij}\, I_{\mathrm{DGL},ij,m} + D_{ij} + N_{ij,m} \nonumber\\
&=& R_k\, f_{ij}\left(I_{Z,m} Z_k P_{Z,ij,m} + I_{\mathrm{EBL}} + I_{\mathrm{DGL},ij,m}\right) \nonumber\\
&+& D_{ij} + N_{ij,m},
\label{eq:eq_sky_model}
\end{eqnarray}
where $G_{ij}=R_k f_{ij}$ is the absolute gain and $I_{Z,m}$ is the mean zodiacal brightness for exposure $m$.
$Z_k$ is the zodiacal spectrum in spectral bin $k$.
$P_{Z,ij,m}$ is a planar gradient term across the FOV.
The term $I_{\mathrm{EBL}}$ is the EBL surface brightness, $I_{\mathrm{DGL},ij,m}$ the DGL surface brightness at pixel $ij$ in exposure $m$, and $D_{ij}$ the dark current.
The noise term $N_{ij,m}$ includes photon and read noise.
The fluctuations of the EBL are small compared with the zodiacal light and also average down over many exposures, so we treat the EBL as uniform within an exposure, while the DGL varies across the sky but is not fixed on the detector.
The estimator sees all of these terms only through the measured exposures, with no simulated or model image used in the calculation.

The flatfield and the dark current of each pixel come from a linear regression of its signal across the exposures against the smooth sky brightness of each exposure at that pixel (Section~\ref{sec:streaming}).
Terms that scale with the sky brightness go into the slope (flatfield), and terms that do not scale with it go into the intercept (dark current).
This is the same separation of gain and offset as in least-squares self-calibration \citep{Fixsen2000}.
Sky structure that is not fixed on the detector, such as the DGL and the residuals of masked sources, falls on different pixels in each exposure, so it adds scatter about the fitted line beyond the noise and largely averages out of the fit, while detector fixed terms such as $f_{ij}$ do not average down.
The small sky-dependent part that remains, for example from DGL with a preferred orientation on the detector, is measured with the jackknife splits of Section~\ref{sec:onsky_jackknife}.
Sections~\ref{sec:spectrum_filter} to~\ref{sec:streaming} describe the separation of the LVF spectral dependence from the spatial gain structure and the solution of the regression.

\subsection{Airglow subtraction}
\label{sec:airglow}

The He\,\textsc{i} $1.083\,\mu$m line emitted by metastable helium in Earth's upper atmosphere falls in Bands~1 and~2 \citep{Hui2026b, Kulkarni2025}.
Its brightness changes with the orbital position and the season \citep{Hui2026b}, and because the line, including any velocity structure, is far narrower than the SPHEREx spectral resolution, its position on the array is fixed by the LVF.
Within one exposure the line brightness is close to uniform on the sky.
Left in place it would accumulate into the flatfield in that wavelength band.
Each exposure is fitted for a single line amplitude $a_m$ against a template $T_{ij}$ of the line's spatial shape, together with a smooth background across the window $|\lambda-1.083|<0.05\,\mu$m, and the scaled template is subtracted before the estimator runs.

The shape of the template is itself corrected against the flight data.
With $e_{ij,m}$ the residual of pixel $ij$ in exposure $m$ after the line amplitude and background of that exposure have been fitted, a straight line in the line amplitude is fitted to the residuals of each pixel,
\begin{equation}
e_{ij,m} = c_{ij} + \Delta T_{ij}\,a_m,
\label{eq:he_refine}
\end{equation}
and its slope $\Delta T_{ij}$ is the least-squares estimate of the error in the template shape.
The template is corrected by adding it,
\begin{equation}
T^{(r+1)}_{ij} = T^{(r)}_{ij} + \Delta T^{(r)}_{ij},
\label{eq:he_iter}
\end{equation}
where $\Delta T^{(r)}_{ij}$ is the slope of Equation~\ref{eq:he_refine} fitted to the amplitudes and residuals of the fit made with $T^{(r)}_{ij}$, and the fit and the correction are repeated until the change falls below a third of the template noise, which takes two rounds in both bands.
The line brightness varies by a large factor between exposures while the detector does not, so an error in the template shape grows with $a_m$, while fixed detector structure goes into the constant $c_{ij}$ and stays in the dark current.
Without the constant, part of that structure would enter the template, because the line is present in every exposure.

The amplitude fit of each exposure leaves out the brightest and faintest $1\%$ of its window values and its $3\sigma$ outliers.
The template correction keeps every value and clips each pixel only at $5\sigma$ of its own scatter among exposures of similar line amplitude, because at the line peak the brightest values of an exposure are mostly line, and leaving them out would make the template too low there.
A multiple of the template only rescales the amplitudes, and a constant or a straight line in wavelength or column across the window is taken up by the background fit of each exposure, so these parts are removed from the correction, and the template keeps its scale and smooth shape.
Pixels with too few exposures or too small a range of line amplitude for the fit, about $0.4\%$ of the window in Band~1 and $0.2\%$ in Band~2, are left uncorrected.
The difference of the corrections derived from the even and the odd exposures gives the noise of the template.
In the line window it adds $0.023$ to $0.030\%$ per pixel to the flatfield, under a third of its statistical error, and $1.3$ to $1.7\times10^{-3}\,\es$ to the dark current, comparable to its statistical error (Table~\ref{tab:dark_budget}).
In Band~1 the line core lies on the array and the amplitude is well constrained, and the dark current shows no arc along the line (Section~\ref{sec:onsky_dark}).
In Band~2 the core falls just beyond the short wavelength edge of the array, so only its long wavelength wing is observed and the per-exposure amplitude is less well constrained than in Band~1.
The line is brightest in the outermost $60$ rows of Band~2, two thirds of which lie below the first spectral channel of the band, and Section~\ref{sec:onsky_dark} compares the dark current there with the rest of the array.
A faint arc along the line remains on its long wavelength side.

\subsection{Dark current}
\label{sec:dark_current}

Dark current does not average down with exposure stacking, so a dark current template $D_{ij}$ is subtracted from each exposure,
\begin{equation}
\Delta S_{ij,m} = S_{ij,m} - D_{ij}.
\label{eq:dc_sub}
\end{equation}
The iteration below starts with $D_{ij}=0$ on the Level~1 exposures (uncalibrated images in engineering units; \citealt{AkesonES2026}), which have no dark current subtracted and no flatfield applied.
The estimator fits each pixel's signal across the ensemble against the smooth brightness of each exposure at that pixel, $x_{ij,m}$ of Section~\ref{sec:elongation}.
The intercept of that fit absorbs any additive term constant across the ensemble, including residual dark current.
The intercept averages over the full ensemble and so provides a dark current template with lower noise than a laboratory one, which comes from a much smaller set of dark exposures.

The brightness estimate of each exposure is built from the exposure itself and contains the dark current as well as the sky.
A single fit then puts part of the dark current into the slope (flatfield), and the intercept recovers only the rest.
We correct this by iterating, subtracting the latest dark current estimate from every exposure before the brightness estimate is built and accumulating the intercepts,
\begin{equation}
D^{(n+1)}_{ij} = D^{(n)}_{ij} + a^{(n+1)}_{ij},
\label{eq:dark_iter}
\end{equation}
with $a^{(n+1)}$ the intercept of the fit made with $D^{(n)}$ removed.
Each cycle fits the sky and the flatfield with the dark current held fixed and then updates the dark current, and the pixel-to-pixel structure converges.
After the three cycles of the delivered products the exchange left between the two maps is about an order of magnitude below their statistical errors (Section~\ref{sec:onsky_leak}).

The iteration cannot recover the average dark current of each fine wavelength bin, because the brightness estimate of each exposure includes this average as if it were sky.
The method is therefore insensitive to this average level and only measures the relative pixel-to-pixel dark current, as it measures the flatfield only relative to the gain.
In the simulations we compare only the relative dark current, not the total dark current (Section~\ref{sec:sim_inputs}).

The average level of each bin has to come from outside the flight data, because an error in it enters every calibrated exposure through Equation~\ref{eq:apply_ff} as a false sky brightness.
We take it from the preflight laboratory dark current measurement $D^{\rm lab}$,
\begin{equation}
D^{\rm restored}_{ij} = D_{ij} + f^{\rm cal}_{ij}\left[L_k\!\left(D^{\rm lab}\right) - L_k\!\left(D\right)\right]_{ij},
\label{eq:dark_restore}
\end{equation}
where $L_k$ is the level of bin $k$ and its left--right slope, fitted to the valid pixels of the bin and evaluated at pixel $ij$, and $f^{\rm cal}$, a flatfield normalized to unit median, gives the correction the shape of the pixel response (Appendix~\ref{app:darkline}).
In Bands~1 and~2 this level is below the detection limit of the laboratory measurement and is set to zero (Appendix~\ref{app:darkline}).

\subsection{Zodiacal gradient correction}
\label{sec:elongation}

Planar gradients in zodiacal light would average down across the exposure ensemble only with a broad sampling of elongation, and a Sun-synchronous orbit does not provide one.
The survey observes near $90^\circ$ solar elongation, and the roll of the observatory is constrained to keep the Sun on the same side of the arrays \citep{Bryan2025}.
The sunward side of the FOV is then always brighter, and the ensemble mean gradient does not vanish.
Uncorrected, it leaks into the flatfield as a left--right tilt (fractional change from the left to the right edge of the array).

To keep this gradient out of the flatfield, the pipeline fits each exposure empirically, with no zodiacal model, using the valid pixels of the exposure within each fine spectral bin.
Those pixels are sigma clipped and fit with a planar tilt, linear in the spatial detector coordinate and independent from bin to bin.
The fitted plane serves as the smooth brightness estimate $x_{ij,m}$ of that exposure in the regression and absorbs its tilt.
A fit to the data of each exposure cannot distinguish a zodiacal gradient from a genuine spatial tilt of the detector gain and removes both.
We keep the per-exposure fit and, after the flatfield fit, restore the detector tilt measured from the zodiacal light where neighboring flight exposures overlap (Section~\ref{sec:onsky_tilt}), with photometry as an independent check (Section~\ref{sec:abscal_check}).

\subsection{Spectral filtering}
\label{sec:spectrum_filter}

The LVF geometry introduces strong spectral variation along one detector axis.
The flatfield is solved separately in each fine wavelength bin, so it carries no channel-to-channel gain variation.
The absolute gain of each channel and its spectral dependence come from the photometric calibration, which reaches an absolute accuracy of $2\%$ ($1\sigma$) or better in most of the $102$ spectral channels \citep{Ashby2026}.
Averaging the selected exposures with the dark current subtracted as in Equation~\ref{eq:dc_sub} and binning by $\lambda_{ij}$ into the $N_\mathrm{ch}$ spectral channels gives a stacked spectrum $F_\mathrm{ch}$.
It measures the product $F(\lambda)=Z(\lambda)\,R(\lambda)$ of the zodiacal spectrum and the wavelength dependent gain.
The degeneracy is broken by a one-dimensional gain function $R_k$ built from independent binned photometric calibration data, combining the star based absolute gain factor, the zodiacal color correction, and the relative pixel solid angle.
The ratio $\hat Z_\mathrm{ch} = F_\mathrm{ch}/R_\mathrm{ch}$ is the zodiacal spectrum itself (H.~Hui et al., in preparation), and in this paper it serves only as a spectral filter.
Each input exposure is divided by $\hat Z(\lambda)$, smoothed with a Gaussian of width $\sigma_\mathrm{smooth}$ in wavelength and interpolated onto the finer grid of $N_k$ bins,
\begin{equation}
\tilde S_{ij,m} = \frac{S_{ij,k,m}}{\hat Z_k},
\label{eq:spec_filtered}
\end{equation}
which divides out the strong change of brightness along the spectral direction, so the remaining structure in each exposure is mostly the flatfield and the smooth zodiacal gradient across the field.

\subsection{Flatfield estimation}
\label{sec:stacking}

\begin{figure}
\centering
\includegraphics[width=\columnwidth]{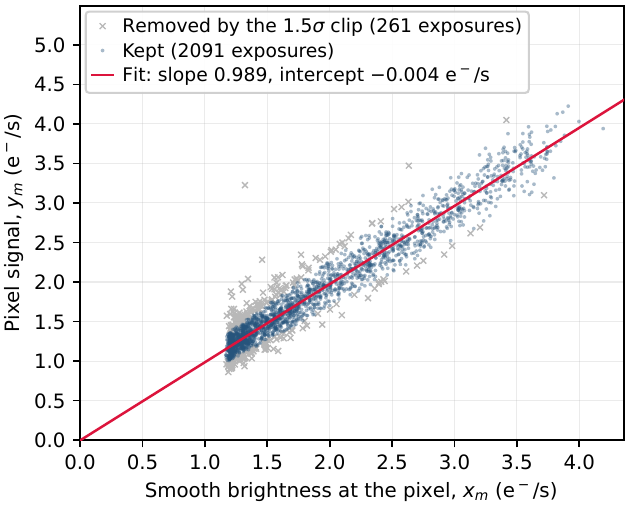}
\caption{Per-pixel regression at a single Band~2 pixel over $3735$ exposures from five survey periods, $2352$ of which have this pixel unmasked.
Each point is one of the $2352$ exposures, with its measured signal plotted against the smooth brightness of that exposure at the pixel.
The slope of the fit gives the flatfield of the pixel and the intercept its dark current relative to the average of its wavelength bin (Section~\ref{sec:dark_current}).
Gray crosses are the samples removed by the $1.5\sigma$ clip on the ratio of signal to brightness (Section~\ref{sec:streaming}).}
\label{fig:pixel_demo}
\end{figure}

The slope fit estimator is a per-pixel linear regression of the masked, spectrally filtered signal against the smooth per-bin brightness of each exposure.
A pixel with a higher response rises faster with the sky brightness, so the slope of the fit measures the unnormalized flatfield $f^0_{ij}$ of the pixel.
A signal that is the same in every exposure, such as the residual dark current, does not change with the sky brightness and goes into the intercept.
Without dark current the intercept is zero and the slope is the average ratio of the pixel signal to the smooth brightness, a normalized stack of the exposures.
Figure~\ref{fig:pixel_demo} shows the fit at a single pixel, where the exposures trace a straight line over a factor of $\sim3.5$ in sky brightness.
Within each spectral bin, unit median is enforced on the slope map to obtain the regression flatfield,
\begin{equation}
f^{\rm reg}_{ij,k} = \frac{f^0_{ij,k}}{\mathrm{med}_{ij}\,f^0_{ij,k}}.
\label{eq:f}
\end{equation}
The delivered relative flatfield follows from Equation~\ref{eq:f_delivered} and the absolute flatfield from Equation~\ref{eq:abs_FF}.
The median is used because a small number of low-response or hot pixels without a bad pixel flag still skew the distribution of the flatfield in each bin.
Mean and median differ by $0.35$ to $1.4\%$ of the normalization in Bands~1 to~6, above the error budget of Section~\ref{sec:error_budget}.
The median normalization is applied to the finished slope map of each bin, after all exposures are accumulated, so it does not change the per-pixel fit.

\subsection{Running sum slope fit}
\label{sec:streaming}

For pixel $ij$ we fit the model $y_{ij,m} = b_{ij}\,x_{ij,m} + a_{ij}$ across exposures $m$, where $y_{ij,m}$ is the masked signal and $x_{ij,m}$ is the smooth per-bin brightness of that exposure.
The fit depends on the data only through five running sums, so it is accumulated one exposure at a time with no need to hold the $1.0$ to $1.4$~TB of exposures of a band in memory.
As each exposure is read we update, for every unmasked pixel,
\begin{eqnarray}
n_{ij} &\mathrel{+}=& 1, \nonumber \\
\Sigma^x_{ij} &\mathrel{+}=& x_{ij,m}, \qquad
\Sigma^y_{ij} \mathrel{+}= y_{ij,m}, \nonumber \\
\Sigma^{xx}_{ij} &\mathrel{+}=& x^2_{ij,m}, \qquad
\Sigma^{xy}_{ij} \mathrel{+}= x_{ij,m}\,y_{ij,m},
\label{eq:accumulators}
\end{eqnarray}
and the exposure is then discarded.
After the last exposure the solution follows in closed form,
\begin{eqnarray}
b_{ij} &=& \frac{n_{ij}\Sigma^{xy}_{ij} - \Sigma^x_{ij}\Sigma^y_{ij}} {n_{ij}\Sigma^{xx}_{ij} - (\Sigma^x_{ij})^2}, \nonumber \\
a_{ij} &=& \frac{\Sigma^y_{ij} - b_{ij}\Sigma^x_{ij}}{n_{ij}},
\label{eq:slope_closed}
\end{eqnarray}
with the slope $b_{ij}$ giving the unnormalized flatfield $f^0_{ij}$ and the intercept $a_{ij}$ the dark current.
Masked samples are never added, so they carry no weight in the fit, and after the clip of the third pass below, $n_{ij}$ is the number of exposures in which pixel $ij$ is unmasked and kept by the clip.
The sums are additive, so subsets of the exposures are processed on separate compute nodes and combined by adding their sums.
For the same reason the regression error decomposes exactly into per-exposure terms, so a coherent feature of the flatfield can be traced to the exposures that produce it (Section~\ref{sec:input_images}).

Outlier rejection needs the per-pixel scatter, so the exposures are read three times, the first pass accumulating the mean of the ratio $r_{ij,m}=y_{ij,m}/x_{ij,m}$ and the second its dispersion $\sigma_{ij}$.
The third pass evaluates Equation~\ref{eq:accumulators} over the samples with $|r_{ij,m}-\bar r_{ij}| < \kappa\sigma_{ij}$, with $\kappa=1.5$ (Table~\ref{tab:rec_pars}).

\section{Validation with simulations}
\label{sec:validation}

The pipeline is validated on simulated exposure sets with a known flatfield and dark current input.
The simulated sky comes from the SPHEREx sky simulator \citep{Crill2025}, which implements a modified \citet{Kelsall1998} zodiacal model on the survey pointing.
It carries the real geometry and distribution of FOV gradients of the survey.

\subsection{Simulated exposure sets}
\label{sec:sim_inputs}

Each calibrated exposure carries the sky simulator's modeled zodiacal surface brightness image $Z^\mathrm{mod}_{ij,m}$, computed for that exposure's exact pointing and epoch.
The simulated zodiacal layer contains no sources, no noise, and no imprint of the detector flatfield, and it retains the FOV gradient of the zodiacal foreground.
Simulated instrumental exposures are built by applying a known input flatfield and adding a known input dark current, $S^\mathrm{sim}_{ij,m}=Z^\mathrm{mod}_{ij,m}\,G^\mathrm{in}_{ij}+D^\mathrm{in}_{ij}$ in units of $\es$, where $D^\mathrm{in}$ is a dark current with the measured structure of each band, taken from the flight calibration and added without noise.
The estimator is run on these exposures and the recovered flatfield is compared to the input pixel by pixel.

Three datasets of increasing realism are built on the same exposures.
The first two are noiseless zodiacal-only simulations, one with an idealized input of a unity flatfield and no dark current and one with a realistic input.
The realistic input is a flatfield with the measured pixel-to-pixel and large-scale structure of each band, taken from the flight calibration, together with the dark current $D^\mathrm{in}$.
The third dataset adds realistic photon and read noise, drawn from the per-exposure variance layer, to the realistic input on the simulated sky.

\begin{figure*}
\centering
\includegraphics[width=\textwidth,height=0.78\textheight,keepaspectratio]{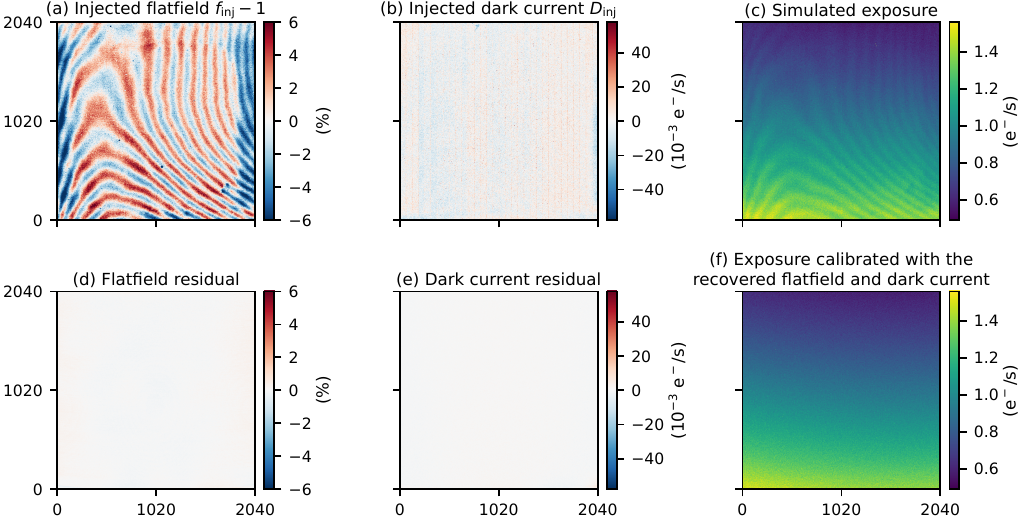}
\caption{Injection test for Band~6 at the full first-year depth, with the realistic input and the measured noise. Top: (a) the injected flatfield, (b) the injected dark current, and (c) one simulated exposure made by applying them and the noise to the zodiacal model of that exposure. Bottom: (d) the flatfield residual and (e) the dark current residual against the injected input, and (f) the same exposure calibrated with the recovered flatfield and dark current. The $\pm6\%$ fringing of the input is absent from the flatfield residual (d) and from the calibrated exposure (f). Panels (a) and (d) share one color scale, as do (b) and (e), and (c) and (f). On this scale the residuals (d) and (e) are close to zero. The largest structure of the flatfield residual is the parabolic column profile of Section~\ref{sec:sim_unity}, $+0.23\%$ from edge to center with this input against $+0.13\%$ with the idealized input. Residual distributions are shown in Figure~\ref{fig:recovery_hist}, depth scaling in Figure~\ref{fig:noise_scaling}. Band~6 is shown as an example, and the recovery errors of all bands are in Table~\ref{tab:sim_bands}.}
\label{fig:b6_recovery}
\end{figure*}

\begin{figure}
\centering
\includegraphics[width=0.94\columnwidth]{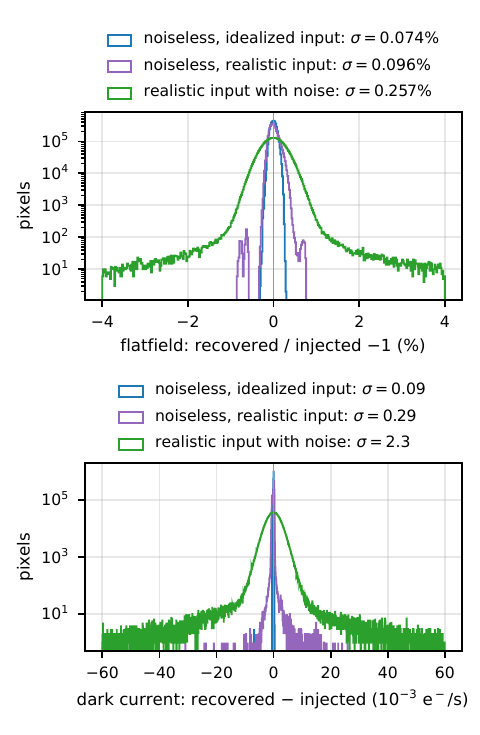}
\caption{Band~6 recovery residuals of the three simulated datasets at the full first-year depth for the flatfield (top) and the dark current (bottom). The flatfield medians are below $0.01\%$ in the two datasets with the realistic input, which differ mainly in scatter. The recovery errors of all bands are in Table~\ref{tab:sim_bands}.}
\label{fig:recovery_hist}
\end{figure}

All datasets use one common set of $10^4$ exposures, taken from five survey periods between 2025 June and 2026 January, each of which covers the full range of ecliptic latitude.
Subsets of $500$, $1000$, $2000$, $4000$ and $7000$ exposures, each contained in the next larger one, give the error as a function of the number of exposures $N_\mathrm{exp}$.
All three datasets are also run up to the full first-year exposure set used for the delivered products, $6.2$ to $8.4\times10^4$ exposures per band, which we call the full depth.
Every run uses the production configuration of Table~\ref{tab:rec_pars} without the airglow subtraction, including the per-exposure gradient fit of Section~\ref{sec:elongation} and the three dark current cycles of Section~\ref{sec:dark_current}.
The gradient fit removes the zodiacal gradient together with any left--right tilt of the flatfield, and the pipeline restores the detector tilt after the flatfield is derived (Section~\ref{sec:onsky_tilt}), so the comparisons in this section leave the left--right tilt aside.
The simulated sky contains no DGL, airglow, or source residuals, and their effect on the delivered products is tested on the flight data with the jackknife splits of Section~\ref{sec:onsky_jackknife}.
Figure~\ref{fig:b6_recovery} illustrates the chain for Band~6, and Figure~\ref{fig:recovery_hist} shows the distribution of its residuals.

\subsection{Recovery on the simulated sky}
\label{sec:sim_unity}

Table~\ref{tab:tiers} collects the results of the three datasets at the full first-year depth.
An idealized unity input has no pixel-to-pixel structure, so any structure in the recovered $f_{ij,k}$ is an artifact of the method.
Both flatfields are normalized to unit median in each wavelength bin, so the residual has zero median by construction and is judged by its scatter and spatial pattern.
The recovered flatfield differs from unity by $0.03$ to $0.07\%$ per pixel, and its average over each spectral channel varies from channel to channel by $0.01\%$ or less, so the estimator leaves no measurable spectral structure.
The $1\sigma$ scatter here and throughout is the scaled median absolute deviation (scaled MAD).
In no band does the scatter fall as quickly as $N_\mathrm{exp}^{-1/2}$ (Figure~\ref{fig:noise_scaling}), which shows it is a systematic limit.

The brightness estimate of each exposure is a planar tilt, linear in the spatial coordinate, so it cannot follow the curvature of the zodiacal light across the FOV, and that curvature passes into the recovered flatfield as a parabolic column profile of the same shape in all six bands.
Its edge to center amplitude is $+0.07$ to $+0.13\%$ in every band, with an edge-to-edge linear component of at most $0.01\%$.
Fitting the same planar tilt to the zodiacal model layers of the common exposure set leaves a curvature of $+0.07$ to $+0.16\%$ edge to center, close to the amplitude of the parabola in the recovered flatfield, which confirms its origin.
The parabola is symmetric about the center of the array, so the tilt measurement, which compares the two edges, is insensitive to it, and the linear tilt correction leaves it unchanged.
We do not add a quadratic term to the per-bin fit, because it would also absorb any real quadratic structure of the flatfield, so the parabola remains in the delivered products and is carried in the error budget (Section~\ref{sec:error_budget}).

With the realistic input the recovery error grows only by a factor of $1.3$ to $1.6$ (Table~\ref{tab:sim_bands}), even though this input carries $1.6\%$ of pixel-to-pixel structure, so the estimator reproduces a structured flatfield nearly as well as a uniform one.
The interference fringing of Bands~5 and~6 reaches $\pm6\%$ in Band~6 and is reproduced to $\pm0.3\%$, and as with the idealized input the scatter does not fall as $N_\mathrm{exp}^{-1/2}$.

With the realistic input the recovered dark current carries an error of $0.09$ to $0.29\times10^{-3}\,\es$, $1.1$ to $3.1$ times the error with the idealized input, against a factor of $1.3$ to $1.6$ for the flatfield (Table~\ref{tab:sim_bands}).
On the common set of $10^4$ exposures, removing the injected dark current from the realistic input changes the dark current error by $4\%$ or less in Bands~1, 2, 3, and~6 and lowers it to $0.74$ and $0.56$ of its value in Bands~4 and~5 (last two columns of Table~\ref{tab:sim_bands}).
The injected dark current therefore adds to this error only in Bands~4 and~5, and the rest comes from the estimator and the structure of the flatfield.

At the dichroic transition near $2.42\,\mu$m in Bands~3 and~4 the response changes faster with wavelength than any practical wavelength bin can follow, so the per-bin model does not work there.
The response changes by up to $13\%$ in Band~3 and $18\%$ in Band~4 across one bin.
A flatfield with unit median in each bin keeps that change inside the bin.
It then rises or falls across each bin and jumps back at the next bin edge.
We remove this sawtooth by dividing out a smooth curve of the sky signal.
The curve $m(\lambda)$ is the median of the stacked sky signal, the mean dark-subtracted signal of each pixel, over the valid pixels in $0.2$\,nm windows of wavelength.
The median of $m(\lambda_{ij})$ over bin $k$ is $M_k$.
In each bin of the dichroic transition, $2.375$ to $2.429\,\mu$m in Band~3 and $2.395$ to $2.505\,\mu$m in Band~4, the flatfield is multiplied by the factor $F_{ij}$,
\begin{equation}
F_{ij} = \frac{M_k}{m(\lambda_{ij})}.
\label{eq:dbs}
\end{equation}
The factor keeps the median of each bin.
The smooth response inside these bins then belongs to the one-dimensional gain.
In these bins the gain is taken at the wavelength of each pixel, $R(\lambda_{ij})$, in place of $R_k$.
The change of the flatfield across a typical dichroic bin falls from $3.0$ to $0.12\%$ in Band~3 and from $3.8$ to $0.17\%$ in Band~4.
In the tenth of the bins with the largest change it falls from $10.7$ to $0.49\%$ in Band~3 and from $14.1$ to $1.8\%$ in Band~4.
The remainder in Band~4 lies in the bins below $2.425\,\mu$m.
The dichroic rows in the calibrated spectral images are still delivered with a flag, their left--right tilt is taken from photometry, and the statistics of this section exclude them.

\begin{deluxetable}{@{}lccc@{}}
\tabletypesize{\footnotesize}
\tablecaption{Recovery of the injected input in the three datasets at the full first-year depth, $6.2$ to $8.4\times10^4$ exposures per band, with the dichroic rows of Bands~3 and~4 excluded. Scatter is the per-pixel scaled MAD of the recovered flatfield or dark current against its input, quoted as the range over the six bands. Medians are the largest magnitude over the six bands, and the per-bin normalization sets the median of the idealized dataset to zero.\label{tab:tiers}}
\tablehead{\colhead{Dataset} & \colhead{Flatfield} & \colhead{Flatfield} & \colhead{Dark current scatter} \\
\colhead{} & \colhead{median} & \colhead{scatter} & \colhead{($10^{-3}\,\es$)}}
\startdata
noiseless, idealized & $0$ & $0.03$--$0.07\%$ & $0.03$--$0.17$ \\
noiseless, realistic & $\le0.02\%$ & $0.04$--$0.10\%$ & $0.09$--$0.29$ \\
with noise & $\le0.01\%$ & \FDNOISE & $1.7$--$2.3$ \\
\enddata
\end{deluxetable}

\subsection{Recovery with noise and depth}
\label{sec:sim_noise}

In the simulated dataset that includes realistic noise, a single exposure measures each pixel with a noise $\sigma_\mathrm{pix}$ of $10$ to $20\%$, which is dominated by photon noise from the zodiacal light in a typical pixel.
As a result, the final flatfield precision comes from combining many exposures.
The flatfield $f_{ij,k}$ is modeled as a regression slope against the sky brightness of each exposure, so for $N_\mathrm{exp}$ exposures its error is expected to fall as $\sigma_\mathrm{pix}/\sqrt{N_\mathrm{exp}}$ and also depends on the lever arm of the fit (spread of sky brightness over the exposures).
A wide range of zodiacal brightness, which comes largely from its change with ecliptic latitude, gives a long lever arm and a small error,
\begin{equation}
\frac{\sigma_f}{f} \;\simeq\; \frac{\sigma_\mathrm{pix}}{\sqrt{N_\mathrm{exp}}\,\Delta},
\label{eq:slope_error}
\end{equation}
where $\Delta$ is the exposure to exposure standard deviation of the zodiacal brightness divided by its mean, $30$ to $47\%$ on the common exposure set and smallest in Bands~5 and~6, where the weaker lever arm raises the error.
The error falls from $1.2$ to $2.8\%$ per pixel at the smallest subset of $500$ exposures to \FDNOISEtxt\ at the full depth.
Of the estimator choices we tested with noise, only the $1.5\sigma$ ratio clip improves the precision, lowering the error by about $40\%$ against no clipping in a Band~4 test, while inverse variance weighting and discarding the middle of the brightness distribution change it by a few percent.
The simulations use the same clip and recover the input with a median offset of at most $0.02\%$ (Table~\ref{tab:tiers}), showing this procedure does not bias the result.

\begin{figure*}
\centering
\includegraphics[width=\textwidth]{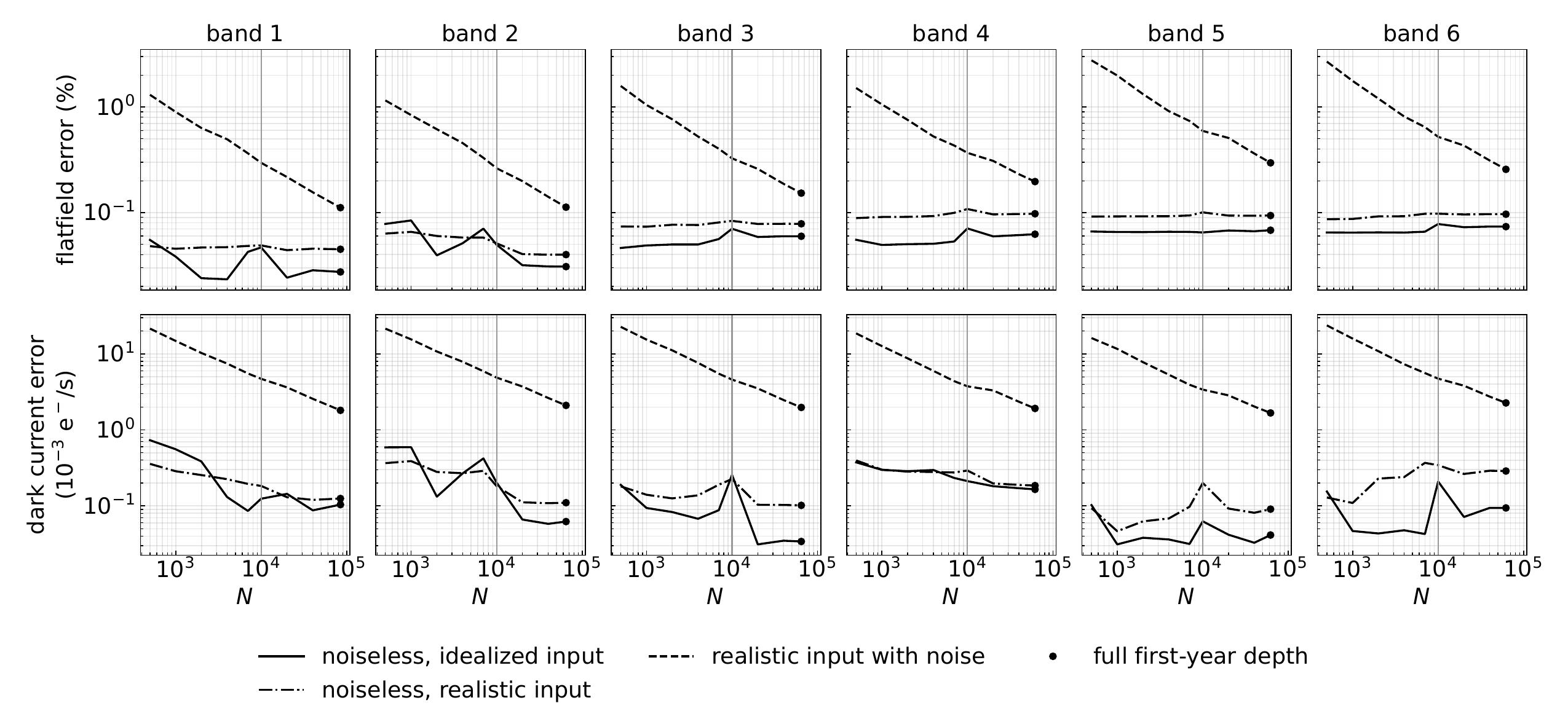}
\caption{Flatfield (top) and dark current (bottom) recovery error against the number of exposures, one column per band, for the three datasets. Measurements up to the vertical line at $N_\mathrm{exp}=10^4$ come from the common exposure set and those beyond it from subsets of the full first-year set, with dots at the full depth. The two noiseless datasets carry no statistical part, and in the dark current at the full depth the realistic input gives $1.1$ to $3.1$ times the error of the idealized input, which has a uniform flatfield and no injected dark current.}
\label{fig:noise_scaling}
\end{figure*}

The total error has two parts.
The statistical part comes from the noise of each exposure, which is independent between exposures and so averages down as $N_\mathrm{exp}^{-1/2}$.
The systematic part comes from the method itself, for example the parabolic column profile of Section~\ref{sec:sim_unity}, and does not average down with more exposures, although it changes with the sky that each set of exposures samples.
The two add in quadrature,
\begin{equation}
\sigma_f(N_\mathrm{exp}) = \sqrt{\frac{A_N^2}{N_\mathrm{exp}} + \sigma^2_\mathrm{floor}},
\label{eq:sigma_of_N}
\end{equation}
where $A_N$ is the statistical error scaled to a single exposure, which Equation~\ref{eq:slope_error} predicts to be $A_N\simeq\sigma_\mathrm{pix}/\Delta$, and the constant $\sigma_\mathrm{floor}$ is the systematic error of the method.
Figure~\ref{fig:noise_scaling} shows the error of the three datasets from $N_\mathrm{exp}=500$ to the full depth, each against its own injected input.
The two noiseless datasets have no statistical part, so their errors change with $N_\mathrm{exp}$ only through the sky each subset samples, and they measure the systematic error of the method in the best case, $0.03$ to $0.10\%$ for the flatfield (Table~\ref{tab:tiers}).
On the common exposure set the dataset with noise follows $A_N=27$ to $60\%$, which agrees with the expectation $\sigma_\mathrm{pix}/\Delta$ of Equation~\ref{eq:slope_error} to within $23\%$ in every band, so the statistical error follows from the noise of one exposure and the brightness range of the set.
We also fit Equation~\ref{eq:sigma_of_N} to nested subsets of the full first-year set, from $N_\mathrm{exp}=2\times10^4$ to the full depth.
For the dataset with noise the fit gives $A_N=28$ to $71\%$ and a $\sigma_\mathrm{floor}$ of $0.03$ to $0.11\%$, within $0.02\%$ of the noiseless level in every band, so the error from noise falls as $N_\mathrm{exp}^{-1/2}$ with no constant part of its own.
In the dataset with noise the dark current is recovered to \FDNOISEDARKtxt\ at the full depth.

\begin{figure}
\centering
\includegraphics[width=0.98\columnwidth]{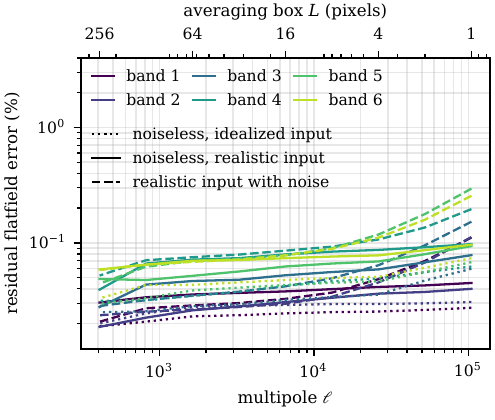}
\caption{Residual flatfield error of the three simulated datasets after averaging an $L\times L$ box (Equation~\ref{eq:sigma_ell}), against the approximate multipole $\ell$ that the box corresponds to, full first-year exposure set, dichroic rows excluded. Color marks the band, line style the dataset.}
\label{fig:cov_inj}
\end{figure}

Resolved by spatial scale, the error separates into components with different origins (Figure~\ref{fig:cov_inj}).
With both maps normalized to unit median in each fine wavelength bin, the residual of pixel $ij$ against the injected input is $\epsilon_{ij}=f^\mathrm{rec}_{ij}/f^\mathrm{in}_{ij}-1$.
The scatter over the array of its median in boxes $q$ of $L\times L$ pixels,
\begin{equation}
\sigma(\ell) = \mathrm{MAD}_q\!\left(\mathrm{med}_{ij\in q}\,\epsilon_{ij}\right),
\label{eq:sigma_ell}
\end{equation}
is the error at the multipole $\ell\simeq180^\circ/(6\farcs15\,L)$ of the box, with $6\farcs15$ the pixel scale.
Boxes with fewer than $60\%$ valid pixels are dropped, and the median is used because a diffuse analysis masks outlying pixels before averaging.
At $L=1$, $\ell\simeq10^5$, $\sigma$ is the per-pixel error, and at $L=256$, $\ell\simeq400$, it is the error left in a $256$ pixel average, $26'$ on the sky.
We give scales as multipoles because fluctuations of the EBL are measured as an angular power spectrum, and multipoles put a flatfield error on the same scale as that measurement.
These multipoles refer to the detector frame of one exposure, and they do not carry over one to one to a sky map, which combines many exposures taken at different detector positions and orientations \citep{Cukierman2026}.
White noise, uncorrelated between pixels, falls as $\sigma\propto1/L$, so a curve that flattens toward low $\ell$ indicates an error that is correlated over large scales.
On the simulated sky the error falls from its per-pixel value to $0.021$ to $0.058\%$ at $\ell\simeq400$ with noise and to $0.019$ to $0.059\%$ without noise.
Adding noise to the model raises the per-pixel error two- to threefold but changes the large-scale value by at most a third, because the noise is white and largely averages out in a box, while the systematic part is correlated across the array.
The per-pixel error sets the limit for work on individual pixels and the error at $\ell\simeq400$ the limit for analyses that average over large areas, so the error budget carries both.
Neither includes the left--right tilt, whose residual after the correction is given in Section~\ref{sec:onsky_tilt}.

\begin{deluxetable*}{cccccccccc}
\tabletypesize{\footnotesize}
\tablecaption{Recovery error of the three datasets in each band, the per-pixel scatter of the recovered relative flatfield or dark current against its own input, with the dichroic rows of Bands~3 and~4 excluded. The first six columns are at the full depth. The last three are the noiseless datasets on the common set of $10^4$ exposures, where the realistic input is also run without the injected dark current $D^\mathrm{in}$. Flatfield errors are in percent and dark current errors in $10^{-3}\,\es$.\label{tab:sim_bands}}
\tablehead{\colhead{} & \multicolumn{3}{c}{Flatfield, full depth} & \multicolumn{3}{c}{Dark current, full depth} & \multicolumn{3}{c}{Dark current, $10^4$ exposures} \\ \cline{2-4} \cline{5-7} \cline{8-10}
\colhead{Band} & \colhead{idealized} & \colhead{realistic} & \colhead{with noise} & \colhead{idealized} & \colhead{realistic} & \colhead{with noise} & \colhead{idealized} & \colhead{realistic, no $D^\mathrm{in}$} & \colhead{realistic}}
\startdata
1 & 0.027 & 0.045 & \FDNa & 0.104 & 0.125 & 1.81 & 0.124 & 0.188 & 0.183 \\
2 & 0.031 & 0.040 & \FDNb & 0.062 & 0.110 & 2.10 & 0.202 & 0.183 & 0.182 \\
3 & 0.060 & 0.078 & \FDNc & 0.034 & 0.102 & 1.98 & 0.256 & 0.235 & 0.226 \\
4 & 0.062 & 0.097 & \FDNd & 0.165 & 0.185 & 1.92 & 0.212 & 0.215 & 0.292 \\
5 & 0.068 & 0.094 & \FDNe & 0.041 & 0.091 & 1.67 & 0.063 & 0.111 & 0.200 \\
6 & 0.074 & 0.096 & \FDNf & 0.094 & 0.288 & 2.27 & 0.209 & 0.339 & 0.343 \\
\enddata
\end{deluxetable*}

\section{On-sky flatfield and dark current}
\label{sec:onsky}

This section derives the SPHEREx flatfield and dark current from the full first-year exposure set and measures their statistical error, the spatial correlation of that error, and their stability in time.
Jackknife tests split the exposures along axes on which a specific systematic error would differ, both to test for that error and to find its source so that the exposure selection can remove it.
The spectral channel binning and the gradient correction are then measured on sky, and the section ends with the error budget.

\subsection{Exposure statistics}
\label{sec:onsky_selection}

\begin{figure}
\centering
\includegraphics[width=0.98\columnwidth]{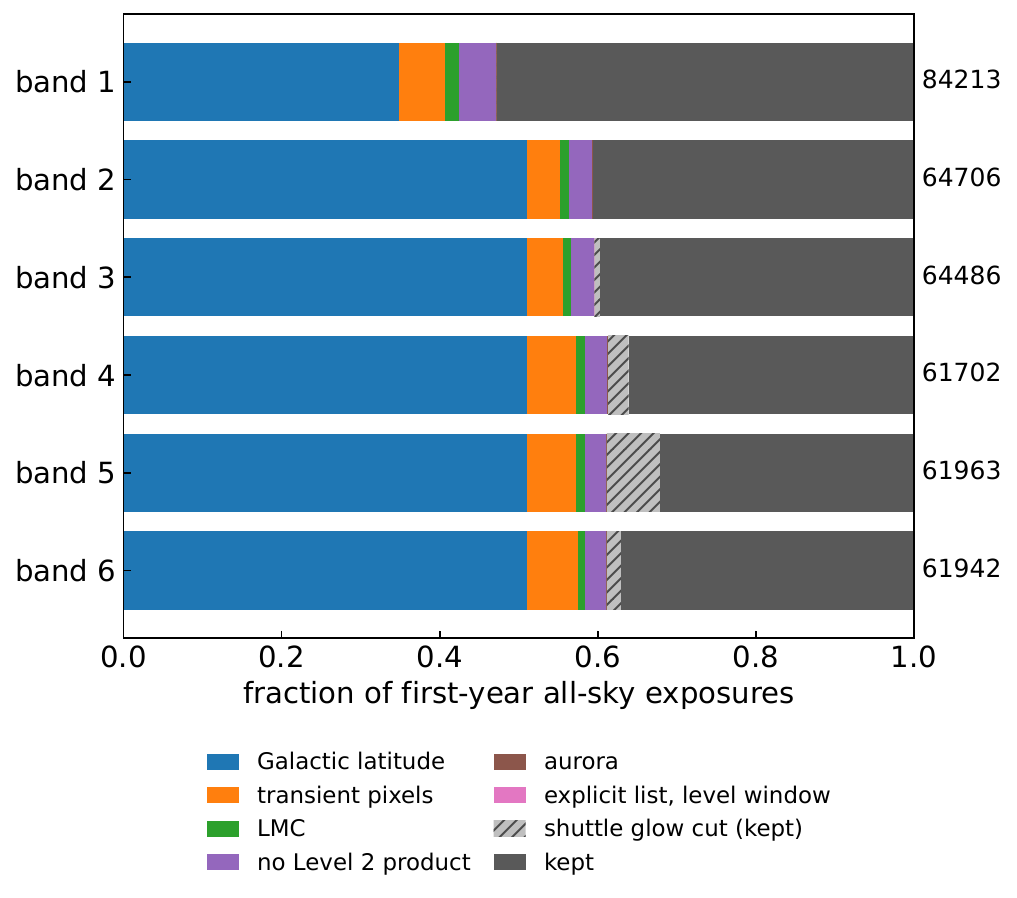}
\caption{Exposure selection used in this pipeline. Each bar shows the first-year all-sky exposures of one band, divided into the fraction removed by each criterion in the order applied and the fraction kept, with the counts of the delivered products at the right. In Bands~3 to~6, where the shuttle glow amplitude is measured, the hatched part of the kept segment holds the exposures that a shuttle glow cut would remove (Section~\ref{sec:onsky_jackknife}). The auroral cut, the explicit list, and the level limits together remove about $0.1\%$ of each band and are too thin to see.}
\label{fig:selection}
\end{figure}

The first-year all-sky survey holds $1.60\times10^5$ exposures per band after the $1.24\times10^4$ taken in SAA passes and the $671$ taken during downlinks are removed.
Figure~\ref{fig:selection} shows the fraction of exposures each criterion of Section~\ref{sec:input_images} removes.
The Galactic latitude cut is the largest, $35\%$ of the exposures in Band~1 and $51\%$ in Bands~2 to~6.
The transient pixel limit removes $4$ to $6\%$ and the LMC radius $1$ to $2\%$, and exposures without a Level~2 product (the exposure calibrated by the SPHEREx data pipeline; \citealt{Akeson2026}) are not used.
The auroral cut removes $110$ to $174$ exposures, and the explicit list and the level limits a few dozen more.
The selection leaves $84{,}213$, $64{,}706$, $64{,}486$, $61{,}702$, $61{,}963$ and $61{,}942$ exposures in Bands~1 through~6, spread over the whole year.

Within each group of four pointings, the first exposure after the large slew points closest to the ram direction and carries the most shuttle glow \citep{Hui2026c}, and the other three are mostly free of it.
The shuttle glow amplitude is measured for the exposures up to 2026 January, and a cut at $2.5$ times its scatter among exposures pointed far enough from the ram direction to carry no glow would remove $1.1\times10^3$ to $1.1\times10^4$ exposures in Bands~3 to~6, the most in Band~5.
Most of these are first exposures after a large slew.
They remain in the delivered products, because the jackknife splits on shuttle glow and on the first exposure after a slew agree within noise per pixel (Section~\ref{sec:onsky_jackknife}).

Per-exposure masking removes $28$ to $43\%$ of each frame, dominated by the source mask.
The number of exposures accumulated at a pixel after masking and clipping, $n_{ij}$ of Section~\ref{sec:streaming}, has a median of $3.1$ to $4.7\times10^4$ over the array and reaches $N_{\max}=3.5$ to $5.3\times10^4$ at the best covered pixel, depending on the band.
The coverage cut of Table~\ref{tab:rec_pars} keeps the pixels whose $n_{ij}$ is at least a set fraction of $N_{\max}$ and retains $99.6$ to $99.8\%$ of the array.
All statistics in this section except those of Table~\ref{tab:ladder_real} cover the full $2040\times2040$ frame on the production grid of $510$ bins.
This frame includes the He\,\textsc{i} $1.083\,\mu$m windows of Bands~1 and~2 and the dichroic rows near $2.42\,\mu$m in Bands~3 and~4.
The simulation statistics of Section~\ref{sec:sim_unity} exclude only the dichroic rows.

\subsection{Derived flatfields}
\label{sec:onsky_flatfields}

\begin{figure*}
\centering
\includegraphics[width=\textwidth]{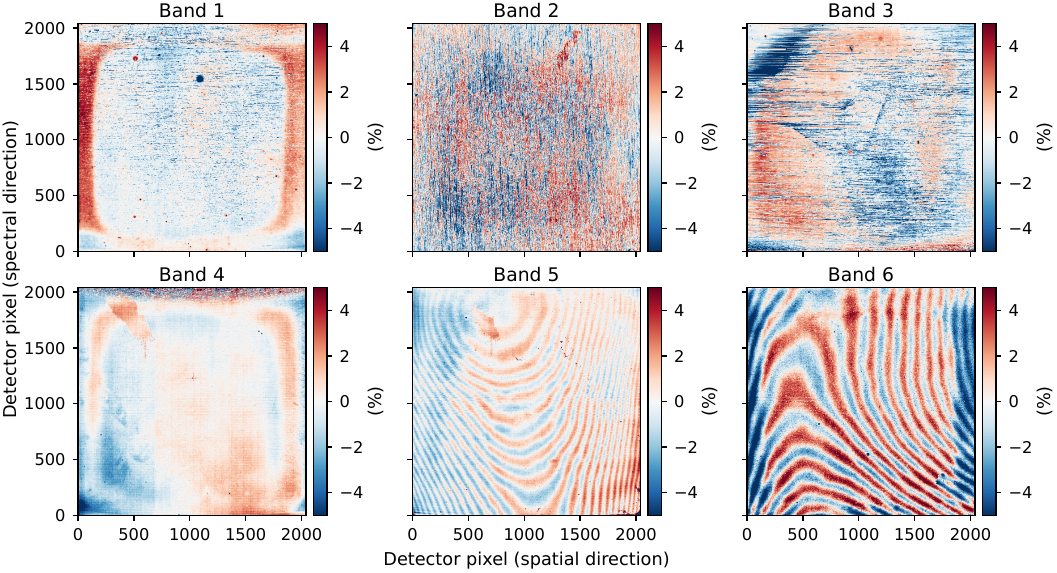}
\caption{Relative flatfield of SPHEREx from the full first-year exposure set, shown as $f_{ij}-1$ on a color scale of $\pm5\%$ common to all panels. The maps include the left--right tilt correction of Section~\ref{sec:onsky_tilt} and are normalized to unit median in each fine wavelength bin so that only the spatial structure remains. They cover the full array with no rows masked, with the dichroic rows of Bands~3 and~4 before the normalization of Equation~\ref{eq:dbs}, and show medians of $4\times4$ pixel boxes, with the pixels below the coverage cut in gray. The curved stripes in Bands~5 and~6 are interference fringes from the gap between the LVF and the detector.}
\label{fig:flatfield_all}
\end{figure*}

Figure~\ref{fig:flatfield_all} shows the relative flatfield from the full first-year exposure set, whose structure is mostly the intrinsic gain variation of the detectors.
Bands~5 and~6 also show interference fringing from the gap between the LVF and the detector.
The fringes are visible there because the fringe period in wavelength grows with wavelength and these bands have the highest spectral resolution.
The passband of each pixel is then too narrow to average the fringes out.
The spacing and orientation of the fringes vary across the array as expected for a thin-film filter \citep{Rosenberg1994}.
The same fringing appears at the dichroic beam splitter transition near $2.42\,\mu$m between Bands~3 and~4, where the steep edge of the dichroic narrows the passband of each pixel and so raises the spectral resolution.
In Band~4 the transition sits in the outermost short wavelength rows, where the fringes show as fine ripples.
These rows carry the dichroic flag and are excluded from the statistics of Section~\ref{sec:validation}, and next to them, with the fine wavelength grid of $510$ bins, the residual structure along the spectral direction is at the level of the rest of the array.

\subsection{Derived dark current}
\label{sec:onsky_dark}

\begin{figure*}
\centering
\includegraphics[width=\textwidth]{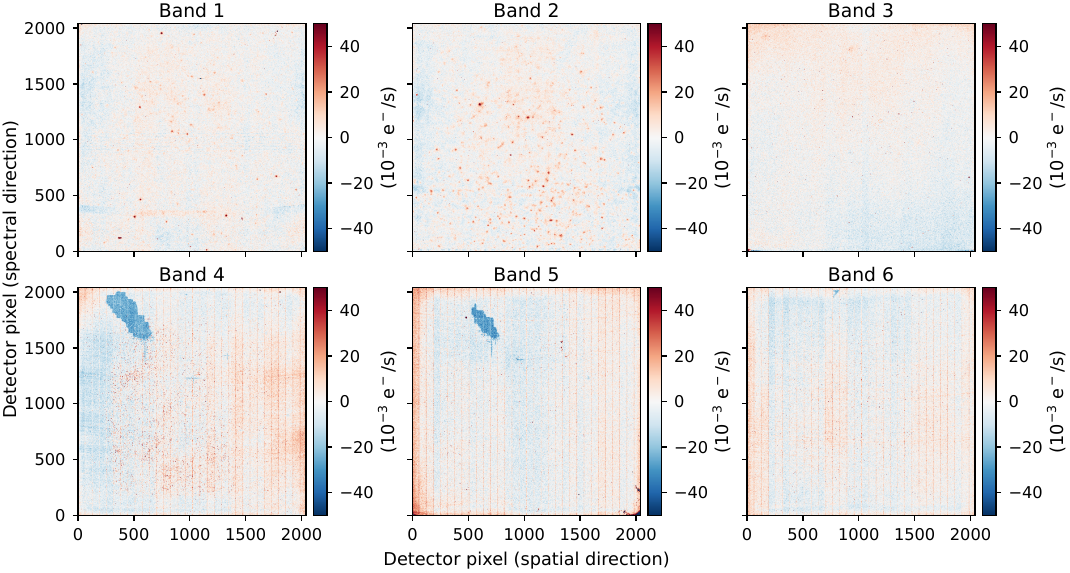}
\caption{Dark current recovered from the full first-year exposure set, with the median of each map removed, shown as medians of $4\times4$ pixel boxes on a common scale of $-0.05$ to $+0.05\,\es$, with the pixels below the coverage cut in gray. The structure includes readout column striping and localized features, and the interference fringes of the flatfield (Figure~\ref{fig:flatfield_all}) do not appear. Its statistical error per pixel is given in Table~\ref{tab:dark_budget}.}
\label{fig:dark_6band}
\end{figure*}

Figure~\ref{fig:dark_6band} shows the dark current from the full first-year exposure set after the iteration and restoration of Section~\ref{sec:dark_current}, with the median of each map removed.
The He\,\textsc{i} $1.083\,\mu$m airglow line (Section~\ref{sec:airglow}) leaves no arc along the line peak of Band~1, where the dark current differs from that of the neighboring rows by at most $2.1\times10^{-3}\,\es$.
The dark current of Band~1 shows a faint arc along the edge of the line fit window ($|\lambda-1.083|=0.05\,\mu$m), curved like the lines of constant wavelength.
In medians of $4\times4$ pixel boxes it lies about $4\times10^{-3}\,\es$ above the neighboring rows at the center of the array and $4$ to $5\times10^{-3}\,\es$ below them at the edges.
The two parts cancel in a median along each row.
Band~2 shows no such arc.
The atmospheric helium line limits measurement of the dark current to a few $10^{-3}\,\es$ inside the line window of either band.
In Band~2 the small-scale structure of the dark current, its scatter on scales of about $10$ to $60$ pixels, is $4.2\times10^{-3}\,\es$ in the outermost $60$ rows, where the line is brightest, $3.2\times10^{-3}\,\es$ over the rest of the line window, and $3.0$ to $3.8\times10^{-3}\,\es$ in the interior of the array.
The outermost few rows of every band carry real edge structure in both the flatfield and the dark current, reaching $1.9\%$ in the flatfield and $1.9\times10^{-2}\,\es$ in the dark current in Band~5, and they are kept without masking.

\subsection{Leakage between flatfield and dark current}
\label{sec:onsky_leak}

The flatfield and the dark current are the slope and intercept of the same fit of the signal of each pixel against the sky brightness of every exposure, so an error in one can pass into the other.
After a single pass the flatfield carries $0.2$ to $0.8\%$ per pixel of dark current structure and the dark current is in error by $3.9$ to $5.9\times10^{-3}\,\es$, both larger than their statistical errors, and each dark current cycle removes about two thirds of the remaining exchange (Appendix~\ref{app:leak}).
After the three cycles of the delivered products $0.004$ to $0.03\%$ remains in the flatfield and $0.10$ to $0.24\times10^{-3}\,\es$ in the dark current, about an order of magnitude below their statistical errors.
In the other direction a structured flatfield adds an error of at most a sixth of the statistical error to the dark current (Section~\ref{sec:sim_unity}).
The intercept also takes up any other additive signal that is the same in every exposure (Section~\ref{sec:dark_current}).
The survey exposures alone cannot separate such a signal from the dark current.

The separation is tested directly on the delivered products of Bands~5 and~6, which carry both interference fringing and readout column striping.
The fringing changes the fraction of the incoming light that reaches each pixel and so scales with the sky brightness like the flatfield, while the striping is an additive signal from the readout electronics that stays the same at any sky brightness like the dark current, and neither feature appears in the other map (Figures~\ref{fig:flatfield_all} and \ref{fig:dark_6band}).
The localized features of Bands~4 and~5, near $(x,y)\approx(450,1750)$ and $(650,1700)$, are detector features that appear in both the flatfield and the dark current.

\begin{figure*}
\centering
\includegraphics[width=\textwidth]{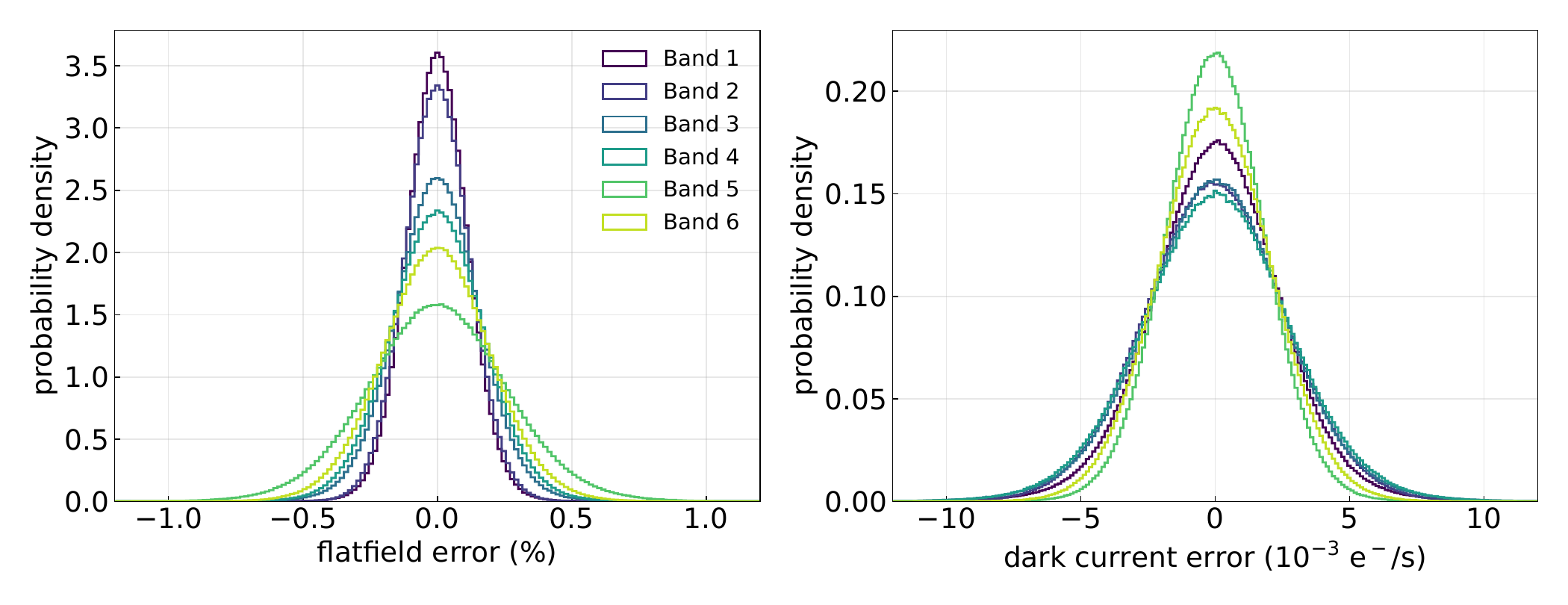}
\caption{Per-pixel error distribution of the delivered flatfield (left) and dark current (right) for each band, from the interleaved halves of the full first-year exposure set and scaled to the error of the full exposure set. The per-pixel statistical errors of the flatfield in Table~\ref{tab:covariance} and of the dark current in Table~\ref{tab:total_error} are drawn from these distributions.}
\label{fig:err_hist}
\end{figure*}

\subsection{Statistical error}
\label{sec:onsky_uncertainty}

We measure the statistical error of the flatfield and dark current by splitting the exposure set into two interleaved halves, alternate exposures in time order, and solving each half on its own.
Everything common to the two solutions cancels in their difference, the true flatfield and dark current but also any error the two halves share, so half the difference carries the random error of the solution from the full exposure set and none of its shared systematic error.
The tilt correction multiplies the flatfield of every subset of exposures by the same factor, so it cancels in this difference and in the stability and jackknife comparisons that follow.
For solutions from $N_\mathrm{exp}=3000$ and $10^4$ exposures, each split into two halves, the error follows $A_N/\sqrt{N_\mathrm{exp}}$ with $A_N=30$ to $63\%$, the same at both depths to within $6\%$ (Table~\ref{tab:ladder_real}).
Carried to the full depth, this $A_N$ predicts the measured error to within $9\%$ in every band, so the statistical error falls as $N_\mathrm{exp}^{-1/2}$ all the way to the full depth.

The statistical error of the delivered flatfield is $0.11$ to $0.25\%$ per pixel, with $95\%$ of pixels within $0.23$ to $0.52\%$ (Figure~\ref{fig:err_hist}), and the statistical error of the dark current is $1.8$ to $2.7\times10^{-3}\,\es$ per pixel, with $95\%$ of pixels within $3.7$ to $5.6\times10^{-3}\,\es$.
By the end of the nominal two-year mission the survey will have about twice as many exposures, so the statistical error is projected to fall by a further factor of about $\sqrt2$, to about $0.08$ to $0.18\%$ per pixel for the flatfield and $1.3$ to $1.9\times10^{-3}\,\es$ for the dark current.

\begin{deluxetable}{ccccc}
\tabletypesize{\footnotesize}
\tablecaption{Per-pixel statistical error $\sigma$ of the flatfield on the sky for a solution from $N_\mathrm{exp}$ exposures, half the scatter of the difference between its two interleaved halves of $N_\mathrm{exp}/2$ exposures each, with the He\,\textsc{i} windows of Bands~1 and~2 and the dichroic rows of Bands~3 and~4 excluded. $A_N=\sigma\sqrt{N_\mathrm{exp}}$, as in Equation~\ref{eq:sigma_of_N}, is listed at $N_\mathrm{exp}=3000$ / $10^4$, with the scatter at $N_\mathrm{exp}=10^4$ over four random splits of the exposures into two halves. $\sigma_\mathrm{floor}$ is the $95\%$ upper limit on the constant term of that equation from the two values of $N_\mathrm{exp}$, with that scatter as the error of each $\sigma$.\label{tab:ladder_real}}
\tablehead{\colhead{Band} & \colhead{$\sigma$ (\%)} & \colhead{$\sigma$ (\%)} & \colhead{$A_N$ (\%)} & \colhead{$\sigma_\mathrm{floor}$} \\
\colhead{} & \colhead{$N_\mathrm{exp}=3000$} & \colhead{$N_\mathrm{exp}=10^4$} & \colhead{$3000$ / $10^4$} & \colhead{(\%)}}
\startdata
1 & 0.545 & 0.301 & 29.9/30.1\,$\pm$\,0.1 & $<0.06$ \\
2 & 0.545 & 0.317 & 29.9/31.7\,$\pm$\,0.9 & $<0.19$ \\
3 & 0.655 & 0.357 & 35.9/35.7\,$\pm$\,0.3 & $<0.08$ \\
4 & 0.734 & 0.407 & 40.2/40.7\,$\pm$\,0.2 & $<0.11$ \\
5 & 1.133 & 0.628 & 62.1/62.8\,$\pm$\,0.1 & $<0.13$ \\
6 & 0.895 & 0.484 & 49.0/48.4\,$\pm$\,0.1 & $<0.01$ \\
\enddata
\end{deluxetable}

\begin{figure}
\centering
\includegraphics[width=0.98\columnwidth]{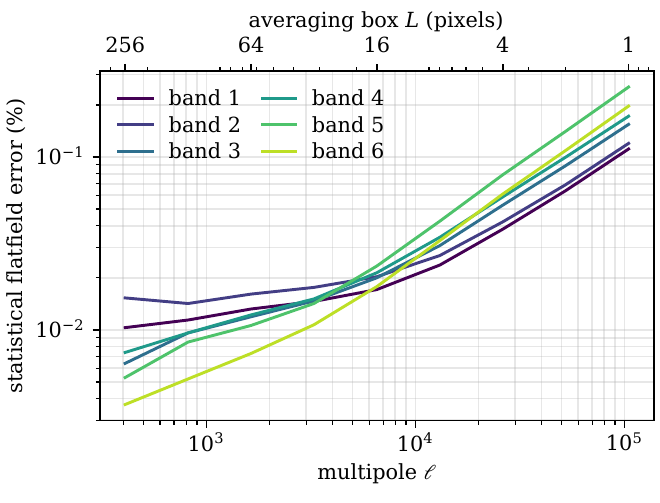}
\caption{Statistical flatfield error from the interleaved halves after averaging an $L\times L$ pixel box, against the approximate multipole $\ell$ that the box corresponds to. The curves flatten at low $\ell$, where the error is correlated between pixels. The systematic error of the simulations (Figure~\ref{fig:cov_inj}) dominates for boxes larger than a few pixels on a side, and is not reduced by increasing the number of exposures analyzed.\label{fig:covariance}}
\end{figure}

Figure~\ref{fig:covariance} gives the statistical error of the flatfield after averaging boxes of $L\times L$ pixels, computed with Equation~\ref{eq:sigma_ell} on half the difference of the two halves, $\epsilon_{ij}=(f^A_{ij}/f^B_{ij}-1)/2$.
Over boxes of $1$ to $8$ pixels the error falls nearly as fast as white noise, so at small scales it is nearly uncorrelated between pixels.
Over boxes of $64$ to $256$ pixels the curves flatten, because part of the statistical error is shared between pixels.
The correlation between two pixels falls smoothly from $1.2$ to $6\%$ for neighboring pixels to $0.1$ to $1.8\%$ for pixels $64$ apart along a row, the width of one readout channel, with no excess at that separation.
After averaging a $256$ pixel box ($\ell\simeq400$) the statistical error is $0.0037$ to $0.015\%$ (Table~\ref{tab:covariance}), $4$ to $27$ times the value for white noise of the same per-pixel size, because the small correlation shared by all pixels of the box does not average down.

Figure~\ref{fig:cov_inj} gives the same measure for the systematic error from the residual of the simulated datasets against a known input, and Figure~\ref{fig:covariance} gives the statistical error alone, from the noise that differs between the two halves.
At $\ell\simeq400$ the systematic error of the noiseless dataset with the realistic input, $0.019$ to $0.059\%$, is larger than the statistical error in every band.

\begin{deluxetable*}{lcccc}
\tablecaption{Statistical flatfield error per pixel and after averaging a $256\times256$ pixel box ($\ell\simeq400$), from the interleaved halves. The uncorrelated column is the box value for white noise of the same per-pixel size, and the ratio is the measured box value divided by it.\label{tab:covariance}}
\tablehead{\colhead{Band} & \colhead{per pixel} & \colhead{$\ell\simeq400$} & \colhead{uncorrelated, $\ell\simeq400$} & \colhead{ratio} \\
\colhead{} & \colhead{(\%)} & \colhead{(\%)} & \colhead{(\%)} & \colhead{}}
\startdata
1 & 0.111 & 0.0103 & 0.00049 & 21 \\
2 & 0.120 & 0.0153 & 0.00057 & 27 \\
3 & 0.154 & 0.0064 & 0.00071 & 8.9 \\
4 & 0.172 & 0.0074 & 0.00083 & 8.9 \\
5 & 0.254 & 0.0053 & 0.00123 & 4.3 \\
6 & 0.197 & 0.0037 & 0.00090 & 4.1 \\
\enddata
\end{deluxetable*}

\subsection{Stability in time}
\label{sec:onsky_stability}

To look for changes of the flatfield in time, the exposure set is divided into thirteen 30-day blocks, from 2025 April to 2026 May.
Each block is solved with the full-year iterated dark current subtracted from every exposure, and also as two interleaved halves that give its statistical error.
Each block flatfield is compared with the full-year flatfield before the tilt correction, and the change of a block is the scaled MAD of $f_\mathrm{block}/f_\mathrm{full}-1$ after averaging $64$ pixel boxes ($\ell\simeq1600$).
Most blocks hold $3.5$ to $9.0\times10^3$ exposures, so their per-pixel noise of $0.31$ to $0.77\%$ would hide a change of a few hundredths of a percent, and averaging the boxes lowers the noise enough to see such a change.
A block changes through the estimator's response to its sky, which differs from block to block in brightness, sky position, scan direction, masking, and exposure count, and through any change of the flatfield in time.

\begin{figure}
\centering
\includegraphics[width=\columnwidth]{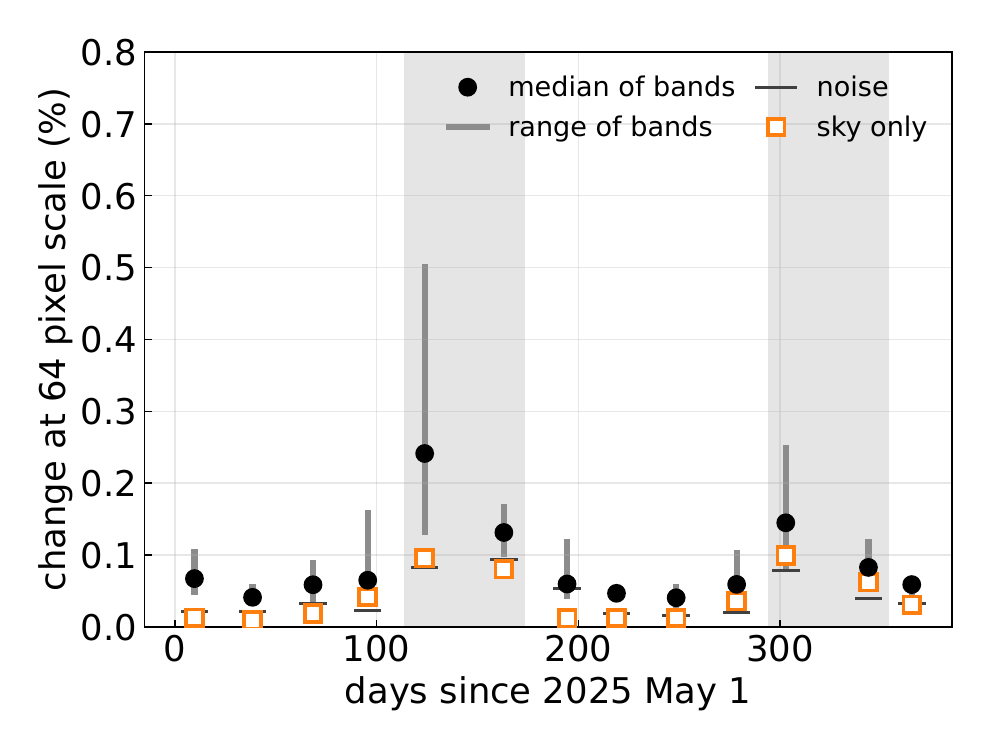}
\caption{Change of each 30-day flatfield from the full-year flatfield after averaging $64$ pixel boxes. The change is the scaled MAD of $f_\mathrm{block}/f_\mathrm{full}-1$ over the array and so is always positive. Circles are the median over bands and gray bars their range, dark ticks the median noise, and orange squares the change expected from the sky of each block alone, with the flatfield held fixed. Gray bands mark the Galactic bulge crossings, and the last block is 25 days long.}
\label{fig:tbin_month}
\end{figure}

Outside the two Galactic bulge crossings the blocks change little (Figure~\ref{fig:tbin_month}), with a median change per band of $0.041$ to $0.064\%$ after averaging the boxes, about $1.4$ to $2.6$ times their noise.
Subtracting the noise in quadrature leaves a median change beyond noise of $0.036$ to $0.051\%$ after averaging the boxes and $0.10$ to $0.15\%$ per pixel.
The blocks of the crossings, 2025 late August to October and 2026 mid-February to April, change most, by up to $0.13$ to $0.51\%$ per band, because the Galactic latitude cut removes much of the sky observed in those months, and leaves only $0.9$ to $5.3\times10^3$ exposures, at high ecliptic latitude and mostly in one scan direction.

The same estimator run on the noiseless zodiacal model layer of each exposure in a block, with a fixed realistic input flatfield and no dark current, gives the change expected from the different sky that each block samples, with no change of the flatfield (orange in Figure~\ref{fig:tbin_month}).
Outside the crossings this change is $0.008$ to $0.025\%$ as a median per band, and its pattern over the array is only weakly correlated with the measured change, with a median correlation of $-0.3$ to $+0.3$ per band between the two maps of $64$ pixel boxes.
In the crossings it reaches $0.08$ to $0.14\%$, and subtracting its map from the measured one removes about a third of the change beyond noise of these blocks, in quadrature, in Bands~1, 3, 4, and~6 and none of it in Bands~2 and~5.
With it removed, the crossing blocks still change about two to three times more than the others.
The small change outside the crossings gives no evidence for a change of the detector and is most likely the response of the estimator to the different sky of each block, which the zodiacal model describes only in part because it contains no DGL, residual sources, or airglow.
The change does not follow the sky brightness of the block in Bands~1, 2, 3, and~5, follows its masking only weakly, and does not follow its Galactic latitude or exposure count.
In Bands~4 and~6 the flatfield change follows the sky level of the block, but the change of the sky calibrated with the block flatfield and dark current does not, because the regression divides the signal of a block between the two maps, whose large-scale changes are anticorrelated.
The jackknife splits of Section~\ref{sec:onsky_jackknife} test this sky dependence on the full-year exposure set.
The split by Galactic latitude separates the exposures near the Galactic plane, where DGL and stars are densest, from those far from it.
Its halves agree within noise per pixel but, like the other sky splits, differ by $1.6$ to $2.0$ times their noise after averaging $64$ pixel boxes, the scale of Figure~\ref{fig:tbin_month}.
The error budget carries this sky-dependent part, $0.04$ to $0.10\%$ of the full-year flatfield.

\begin{figure}
\centering
\includegraphics[width=\columnwidth]{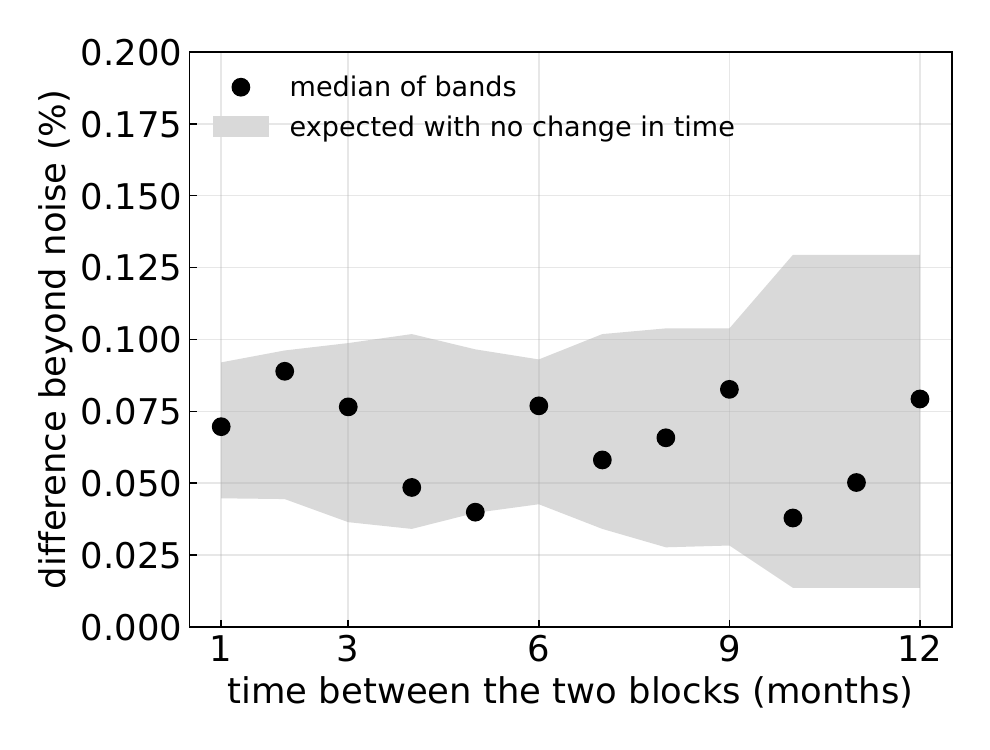}
\caption{Difference of two 30-day flatfields outside the Galactic bulge crossings, beyond their noise and after averaging $64$ pixel boxes, against the time between the two blocks, as the median over bands. The gray band is the range expected with no drift, the central $95\%$ of the same quantity after shuffling the time order of the blocks, as the median over bands.}
\label{fig:tbin_gap}
\end{figure}

If the flatfield drifted, blocks further apart in time would differ more.
The measured difference of two blocks outside the crossings stays within the range expected with no change in time at every separation from one to twelve months (Figure~\ref{fig:tbin_gap}).
The block maps limit a linear drift of the flatfield at $64$ pixel scale to $0.06$ to $0.15\%$ per year and a step between 2025 August and October to $0.03$ to $0.14\%$ ($95\%$ upper limits).
Blocks~1 and~13 cover the same calendar days one year apart and differ by $0.95$ to $1.9$ times a typical pair of blocks, although they do not sample exactly the same sky.
These block-to-block changes are measured between 30-day solutions and do not apply to the full-year products.

\subsection{Jackknife tests}
\label{sec:onsky_jackknife}

The jackknife tests split the same exposure set in two along axes on which a systematic error would differ between the halves (Table~\ref{tab:splits_dr1}).
In the interleaved halves, by contrast, such an error is common to both halves and cancels in their difference.
The axes of the splits we carried out are epoch, Sun side, scan direction, Galactic latitude, ecliptic latitude, the first exposure after a large slew against the rest, and in Bands~3 to~6 the shuttle glow amplitude, on the exposures up to 2026 January where it is measured.
The Sun-side split divides the exposures by whether the field lies east or west of the Sun in ecliptic longitude (trailing or leading side of the Earth's orbit).
Each half is fitted on its own, and the ratio $J$ is the scaled MAD of the half difference divided by its expectation from interleaved halves of the same depth, corrected for the smaller brightness range of some halves, so $J=1$ means the halves differ only by noise.
A systematic error can only raise $J$, so ratios below one come from errors of the expectation, both its noise and a likely bias of the correction for the brightness range.
The scatter of the flatfield ratios below one about one, $0.09$, sets the $2\sigma$ limit at $J=1.18$ for both products, and because it includes that bias, the limit is wider than the noise of the expectation alone would give.

\begin{figure*}
\centering
\includegraphics[width=\textwidth]{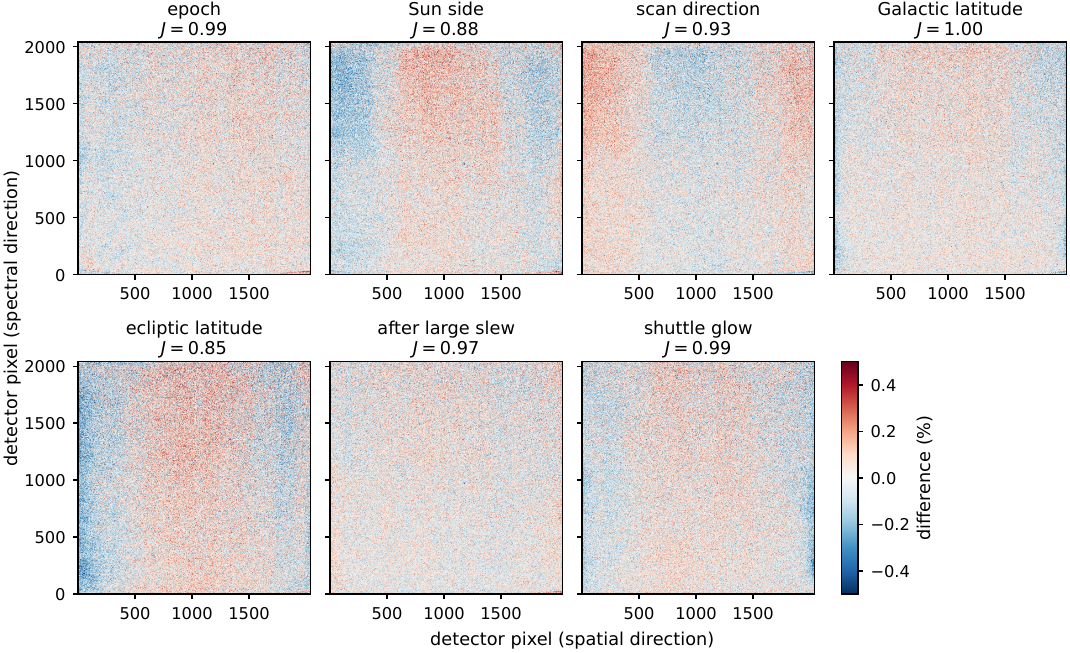}
\caption{Flatfield differences between the two halves of the exposure set, Band~6, for each of the seven jackknife axes, on a $\pm0.5\%$ scale. The two halves are fitted independently and are visually indistinguishable, including the interference fringing, so only their difference is shown. Each panel is labeled with its jackknife ratio $J$.}
\label{fig:splits_flat}
\end{figure*}

\begin{figure*}
\centering
\includegraphics[width=\textwidth]{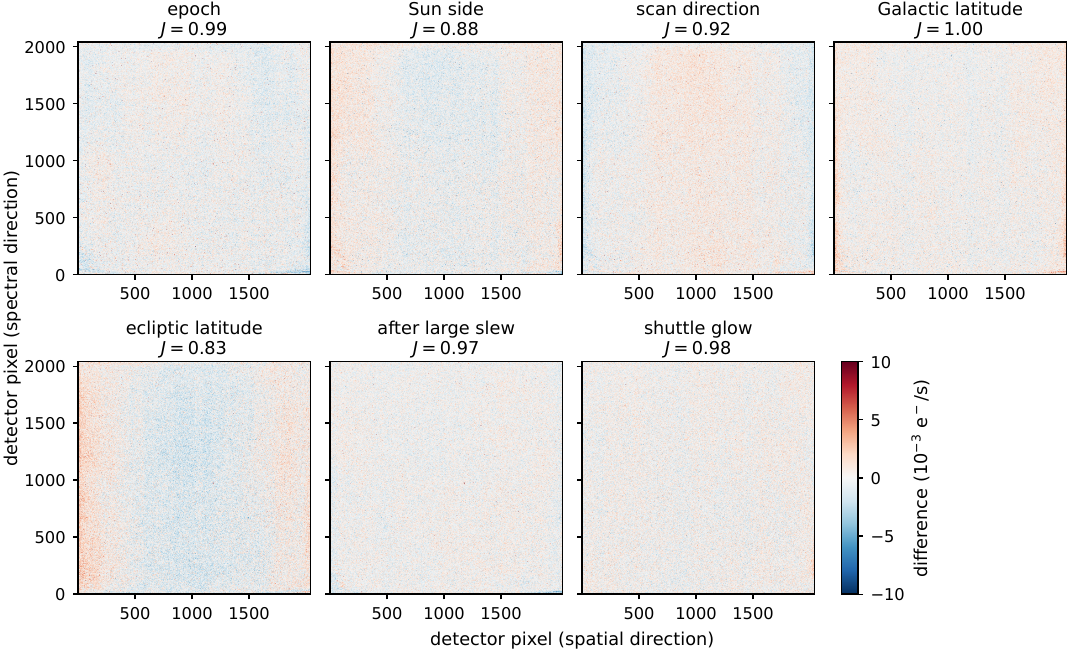}
\caption{Dark current differences between the two halves of the exposure set, Band~6, for the seven jackknife axes, on a $\pm10\times10^{-3}\,\es$ scale. The readout column striping and the localized features of Figure~\ref{fig:dark_6band} cancel in every difference. Each panel is labeled with its jackknife ratio $J$.}
\label{fig:splits_dark}
\end{figure*}

Per pixel every split stays below this limit in every band, with ratios between $0.82$ and $1.14$ for the flatfield and between $0.80$ and $1.09$ for the dark current (Band~6 in Figures~\ref{fig:splits_flat} and \ref{fig:splits_dark}).
The ecliptic latitude split gives $J$ of $0.82$ to $0.95$ for the flatfield and $0.80$ to $0.93$ for the dark current.
These values are below one in every band, a pattern rather than noise.
The halves of this split differ most in sky brightness, so the correction of the expectation for the smaller brightness range is largest here and likely overestimates the noise of these halves.
The largest flatfield ratios, $1.11$ to $1.14$, occur on the epoch, Sun-side, and scan axes of Band~1, which the survey geometry ties together, and correspond to a column change of about $0.1\%$ per pixel between the halves.

After averaging $64$ pixel boxes the halves split by epoch, Sun side, scan direction, and Galactic or ecliptic latitude differ by $1.2$ to $4.6$ times their noise in every band, mostly as one profile along the spatial direction that is the same at all wavelengths and follows the FOV, so that bands viewing the same field through the dichroic share it.
The full-year solution lies $0.5$ to $1.3$ times the half difference from the farther half, and with this measured factor the part of the difference beyond noise on the axis where it is largest is $0.04$ to $0.10\%$ of the full-year flatfield, which the error budget carries as a sky-dependent systematic error.
We keep the first exposures after a large slew, which carry the most shuttle glow, and apply no shuttle glow cut, because the after slew split agrees within noise both per pixel and after averaging the boxes, and the shuttle glow split agrees within noise per pixel and after averaging differs by less than the largest of the other splits.

\begin{deluxetable}{lcccccc}
\tabletypesize{\footnotesize}
\tablecolumns{7}
\tablecaption{Jackknife ratio $J$ of the recovered flatfield and dark current on the full first-year exposure set, with $J=1$ for halves that differ only by noise and $J=1.18$ the $2\sigma$ limit. The shuttle glow axis is measured only in Bands~3 to~6, on the exposures up to 2026 January.\label{tab:splits_dr1}\label{tab:splits_dark}}
\tablehead{\colhead{Split axis} & \multicolumn{6}{c}{Band} \\ \colhead{} & \colhead{1} & \colhead{2} & \colhead{3} & \colhead{4} & \colhead{5} & \colhead{6}}
\startdata
\multicolumn{7}{l}{\emph{Flatfield}} \\
Epoch & 1.14 & 1.10 & 1.02 & 1.02 & 0.95 & 0.99 \\
Sun side & 1.13 & 1.05 & 1.04 & 1.01 & 0.90 & 0.88 \\
Scan direction & 1.11 & 1.04 & 1.04 & 1.00 & 0.90 & 0.93 \\
Galactic latitude & 1.10 & 1.02 & 1.02 & 1.02 & 1.01 & 1.00 \\
Ecliptic latitude & 0.95 & 0.94 & 0.90 & 0.82 & 0.83 & 0.85 \\
After large slew & 1.00 & 1.00 & 1.01 & 0.99 & 0.97 & 0.97 \\
Shuttle glow & \nodata & \nodata & 0.90 & 0.90 & 0.95 & 0.99 \\
\hline
\multicolumn{7}{l}{\emph{Dark current}} \\
Epoch & 1.05 & 1.03 & 1.00 & 1.02 & 0.95 & 0.99 \\
Sun side & 1.09 & 1.08 & 1.02 & 0.99 & 0.90 & 0.88 \\
Scan direction & 1.05 & 1.02 & 1.03 & 0.99 & 0.89 & 0.92 \\
Galactic latitude & 1.08 & 1.02 & 1.02 & 1.03 & 1.01 & 1.00 \\
Ecliptic latitude & 0.84 & 0.93 & 0.87 & 0.80 & 0.81 & 0.83 \\
After large slew & 0.99 & 1.00 & 1.01 & 0.98 & 0.97 & 0.97 \\
Shuttle glow & \nodata & \nodata & 0.89 & 0.88 & 0.95 & 0.98 \\
\enddata
\end{deluxetable}

\subsection{Spectral channel binning}
\label{sec:onsky_channels}

The relative flatfield has unit median within a spectral bin, and the absolute calibration of each bin comes from the photometric calibration, so the choice of binning is part of the product definition.
With the $17$ nominal spectral channels per band, the wavelength, and with it the absolute gain, changes across each channel, and normalizing each channel by a single value leaves a smooth trend along the spectral direction within each channel (residual spectral leakage) of $0.2$ to $2.4\%$ rms in the interior of the array and up to $4.0\%$ at the band edges.
On the $510$ uniform wavelength bins of the production grid the leakage falls to about $0.2\%$ ($0.6$ to $0.7\%$ in Band~3) and agrees with a continuous normalization to within $0.04\%$, so it has converged, and the remaining rms, which may include real row to row structure of the gain, is an upper limit on the leakage of the production grid (Appendix~\ref{app:channels}).
The finer grid also tiles the array, raising the usable fraction from $97.0\%$ to $100\%$ ($99.9\%$ in Band~4).

\subsection{Gradient correction and detector tilt}
\label{sec:onsky_tilt}

\begin{figure}
\centering
\includegraphics[width=\columnwidth]{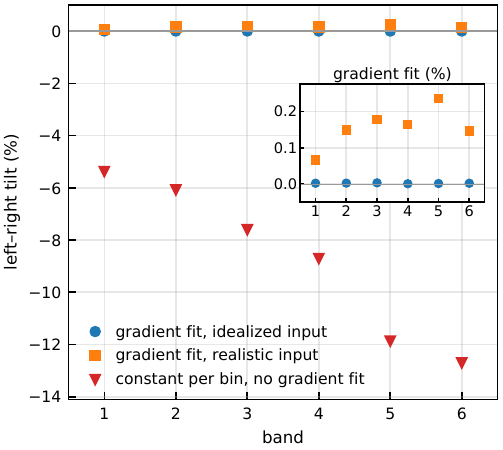}
\caption{Left--right tilt of the recovered flatfield divided by the injected input, against band, on the common set of $10^4$ simulated exposures, with the per-exposure gradient fit for the idealized and realistic inputs and with a constant brightness in each wavelength bin in place of the fit. With the gradient fit the tilt stays within $0.25\%$ of zero in every band (inset).}
\label{fig:sim_ramp}
\end{figure}

Without the per-exposure gradient fit of Section~\ref{sec:elongation} the ensemble mean zodiacal gradient leaks into the flatfield, and on the common set of simulated exposures replacing the fit with a constant brightness in each wavelength bin leaves a spurious tilt of $-5.4\%$ in Band~1 to $-12.7\%$ in Band~6 (Figure~\ref{fig:sim_ramp}).
This leak is $1.5$ to $2.7$ times the zodiacal tilt measured below, because the regression weights the gradient of each exposure by its brightness, and the brightest exposures, near the ecliptic, have the steepest gradients.
With the fit applied the tilt falls to $0.01\%$ or less for an idealized input and to $0.07$ to $0.24\%$ with a structured input flatfield, because the fit also takes out part of the straight line trend that this flatfield has within each wavelength bin.
The full-year flatfield from the regression on the flight data, for which no input is known, has a residual tilt of similar size, $-0.18$ to $-0.28\%$, before the tilt correction.
On noiseless simulated exposures of one survey period with no dark current, a $-5\%$ tilt injected into a unity input flatfield returns as $+0.01\%$, so the fit removes an intrinsic tilt of the detector together with the zodiacal gradient of the sky (Section~\ref{sec:elongation}).
The two could only be told apart if the zodiacal gradient reversed in the detector frame, but the Sun-synchronous survey locks the scan direction to the Sun side, so the sunward edge is always the same edge of the array.
The degeneracy is limited to a linear left--right tilt in each wavelength bin, because that is the only mode the per-exposure fit removes.

\begin{figure}
\centering
\includegraphics[width=0.9\columnwidth]{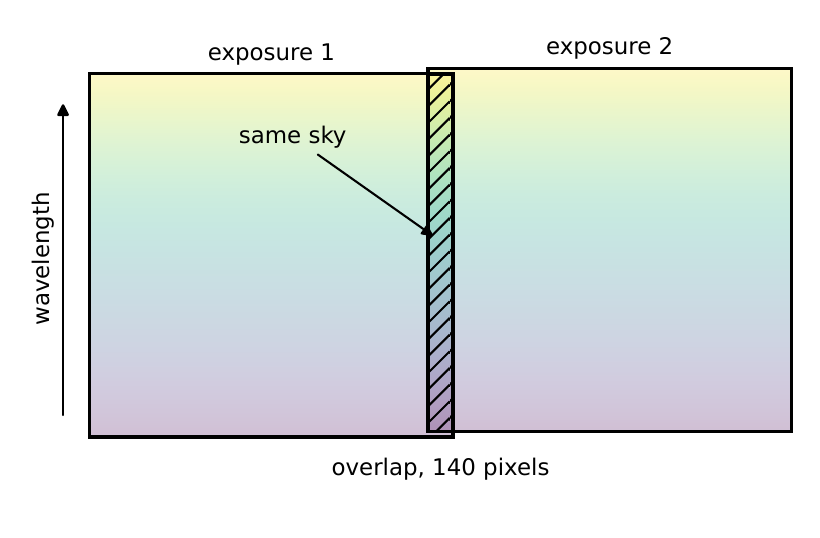}
\caption{Two exposures that cover the same patch of sky at opposite edges. The wavelength changes along the spectral direction, so only pairs whose matched sky falls on nearly the same rows are used.}
\label{fig:overlap_sketch}
\end{figure}

On sky the fit removes a median tilt that runs from $-7.6$ to $+3.6\%$ across the six bands, apart from the bins around the He\,\textsc{i} line, and changes sign inside Band~3, and the detector part of it is measured where neighboring exposures overlap.
Neighboring scan strips overlap by about $140$ pixels, so a patch of sky seen at the right edge of one exposure is also seen at the left edge of another within a few orbits (Figure~\ref{fig:overlap_sketch}), and the ratio of the two measured brightnesses is the gain at the right edge over the gain at the left edge, without needing a zodiacal-light model or a photometric calibration.
The pair ratio holds only for exposures taken close together in time, because the zodiacal brightness in a given direction changes through the year as Earth moves around the Sun.
The measurement uses only the $7.5\times10^3$ pairs of first-year exposures per band taken within about $5$ hours of each other, and the small change within that time cancels because the pairs come in both time orders.
Both exposures are recalibrated from the DR1 flatfield to the full-year flatfield before the tilt correction, and the ratio gives the tilt correction for that flatfield.
In each of $68$ wavelength bins the median ratio of the matched pixels, which rejects stars, gives the tilt across the full array width, assuming the tilt is linear from edge to edge.
Because the wavelength changes along the spectral direction, only pairs whose matched pixels lie within $40$ rows of each other are kept, $732$ to $1178$ per band, and the small brightness difference from the remaining wavelength offset is removed with the sky spectrum.
The tilt in each bin is the median over these pairs, and its uncertainty is the spread of the band median between subsets of at least $100$ pairs split by time order, orbit separation, ecliptic latitude, and offset along the scan, \tiltboundtxt\ depending on the band.

\begin{figure*}
\centering
\includegraphics[width=\textwidth]{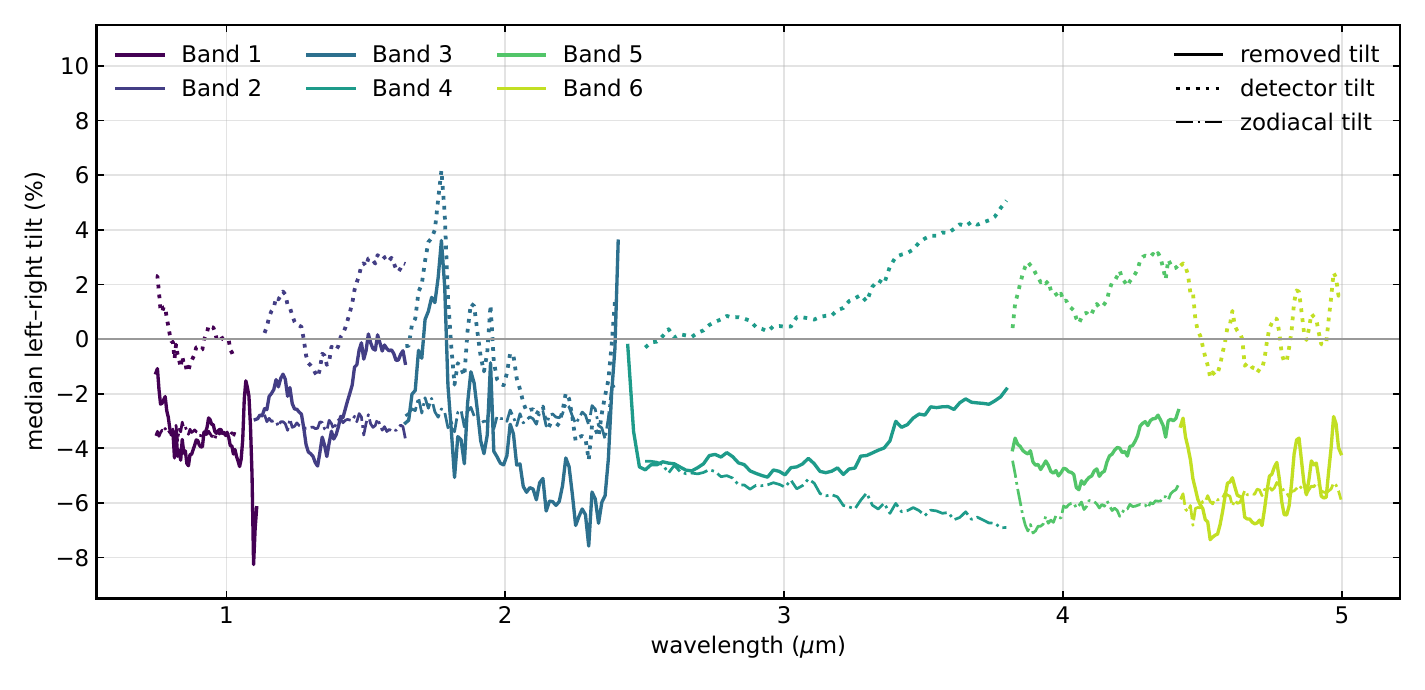}
\caption{Median left--right tilt against wavelength, on $68$ wavelength bins per band, split into the detector tilt and the zodiacal tilt. Solid: the tilt that the per-exposure gradient fit removes at the start of the pipeline, the sum of the zodiacal and detector tilts. Dotted: the detector tilt, measured from the pairs whose matched pixels lie within $40$ rows plus the small tilt already in the full-year flatfield before the correction. Dash dot: the zodiacal tilt, the difference of the two, which is the gradient of the zodiacal light with elongation across the FOV.}
\label{fig:tilt_overlap}
\end{figure*}

\begin{figure}
\centering
\includegraphics[width=\columnwidth]{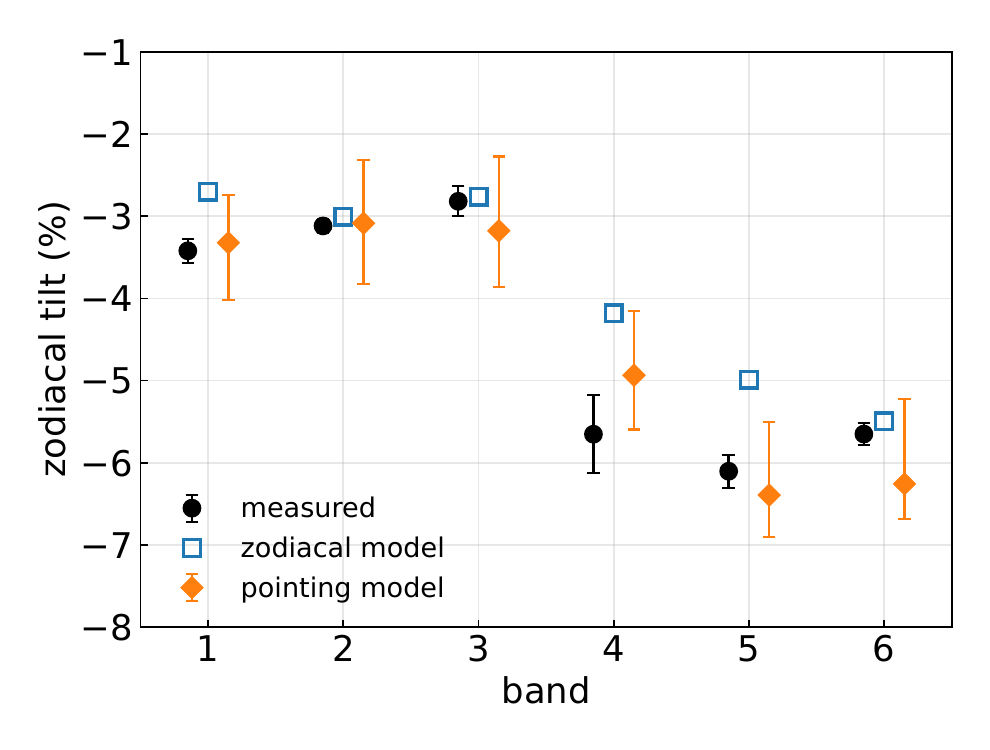}
\caption{Band median zodiacal tilt from three methods. Filled circles, the measured zodiacal tilt of Figure~\ref{fig:tilt_overlap}, the removed tilt minus the detector tilt, with the uncertainty of the pair measurement. Open squares, the zodiacal model layer of the same exposures. Diamonds, the pointing model, the median over different choices in its fit, with bars spanning them.}
\label{fig:zodi_tilt}
\end{figure}

The pair tilt $t$ of Equation~\ref{eq:f_delivered}, the correction applied to the full-year flatfield, has band medians of $-1.1$ to $+2.4\%$.
The tilt removed by the per-exposure fit, $t_{\rm rem}$, is the sum of the detector tilt $t_{\rm det}$ and the zodiacal tilt $t_{\rm zodi}$ (Figure~\ref{fig:tilt_overlap}),
\begin{equation}
t_{\rm rem} = t_{\rm det} + t_{\rm zodi}, \qquad t_{\rm det} = t + t_{\rm reg},
\label{eq:tilt_split}
\end{equation}
where $t_{\rm reg}$ is the small residual tilt of the regression flatfield.
The detector tilt carries most of the change of the removed tilt with wavelength, while the zodiacal tilt changes smoothly with wavelength and is negative in every band, because the left edge of the array faces the Sun throughout the survey.
Its size is $2.8$ to $3.4\%$ in Bands~1 to~3, where sunlight scattered by the dust dominates the zodiacal light, and $5.7$ to $6.1\%$ in Bands~4 to~6, where the thermal emission of the dust becomes important.
The thermal emission comes mostly from warmer dust closer to the Sun and so falls off faster with elongation, and the zodiacal model also predicts this increase (Figure~\ref{fig:zodi_tilt}).

Figure~\ref{fig:zodi_tilt} compares the measured zodiacal tilt with two predictions.
The first is the zodiacal model layer of each exposure, which the SPHEREx sky simulator \citep{Crill2025} computes for that exposure's pointing and epoch from a modified \citet{Kelsall1998} model of the interplanetary dust.
It includes the change of the zodiacal light with elongation across the FOV and so predicts the zodiacal tilt directly.
The second, the pointing model, uses no zodiacal model and is built from the flight data alone.
A tilt of the detector response does not change the mean brightness of an exposure, so a smooth fit of the mean brightness of the exposures nearby on the sky and in time gives the brightness gradient across each exposure.
The three agree in sign in every band, with the measured zodiacal tilt within $0.8\%$ of the pointing model and within $1.5\%$ of the zodiacal model.
In Band~4 the measured zodiacal tilt also steepens across the band by about $2.4\%$, against $1.1\%$ for the model, so either the zodiacal gradient changes across this band more than the model predicts, or part of the rise of the detector tilt is an error of the pair measurement.
We choose the pair measurement for the tilt correction because it has the smallest uncertainty in the band median, below the spread of $1.3$ to $1.6\%$ between different choices in the pointing model fit, and because it depends on no zodiacal model.
We reserve the photometry of Section~\ref{sec:abscal_check} as an independent check of the correction, and an improved photometric measurement may be included in the correction in a later version.

The correction follows Equation~\ref{eq:f_delivered}, with $t$ interpolated from the $68$ measurement bins to the wavelength of each pixel, and the renormalization of each fine wavelength bin leaves the absolute calibration unchanged.
The $26$ of the $408$ measurement bins around the He\,\textsc{i} line and at the dichroic edge have no usable pair measurement, because the airglow changes between the two exposures and the response at the dichroic edge falls too steeply with wavelength, so they take the nearest measured bin around the He\,\textsc{i} line and the left--right tilt of the photometry of Section~\ref{sec:abscal_check} at the dichroic edge.
The correction changes the flatfield by $0.24$ to $0.82\%$ rms, and the delivered dark current is unchanged, because the tilt multiplies the sky term of the regression and not its intercept.
Remeasuring the pairs on exposures calibrated with the corrected flatfield returns band medians within $0.08\%$ of zero and a scatter over the bins of $0.07$ to $0.24\%$, against $0.9$ to $2.6\%$ before the correction.
The edge-to-edge uncertainty of the correction corresponds to $0.02$ to $0.14\%$ rms per pixel.
A tilt spans the whole array and does not average down, so after averaging a $256$ pixel box ($\ell\simeq400$) its rms is the same, of the same order as the systematic error of the estimator at that scale and well above the statistical error there.
The pairs are measured on the Level~2 calibrated spectral images of DR1.
The dark current subtracted in them changes from left to right within each wavelength bin by an amount that a regression on the sky cannot measure (Section~\ref{sec:dark_current}).
It rises in Bands~1 to~3, 5, and~6 and falls in Band~4.
Divided by the sky brightness of the pairs, this change can bias the measured tilt by up to about $0.5\%$ from edge to edge in every band, or $0.03$ to $0.18\%$ rms per pixel, and the error budget carries it as a possible bias, although the bin-by-bin difference between photometry and the pair tilt (Section~\ref{sec:abscal_check}) shows no relation to it, with a correlation of $0.1$ or less.

\begin{figure*}
\centering
\includegraphics[width=\textwidth]{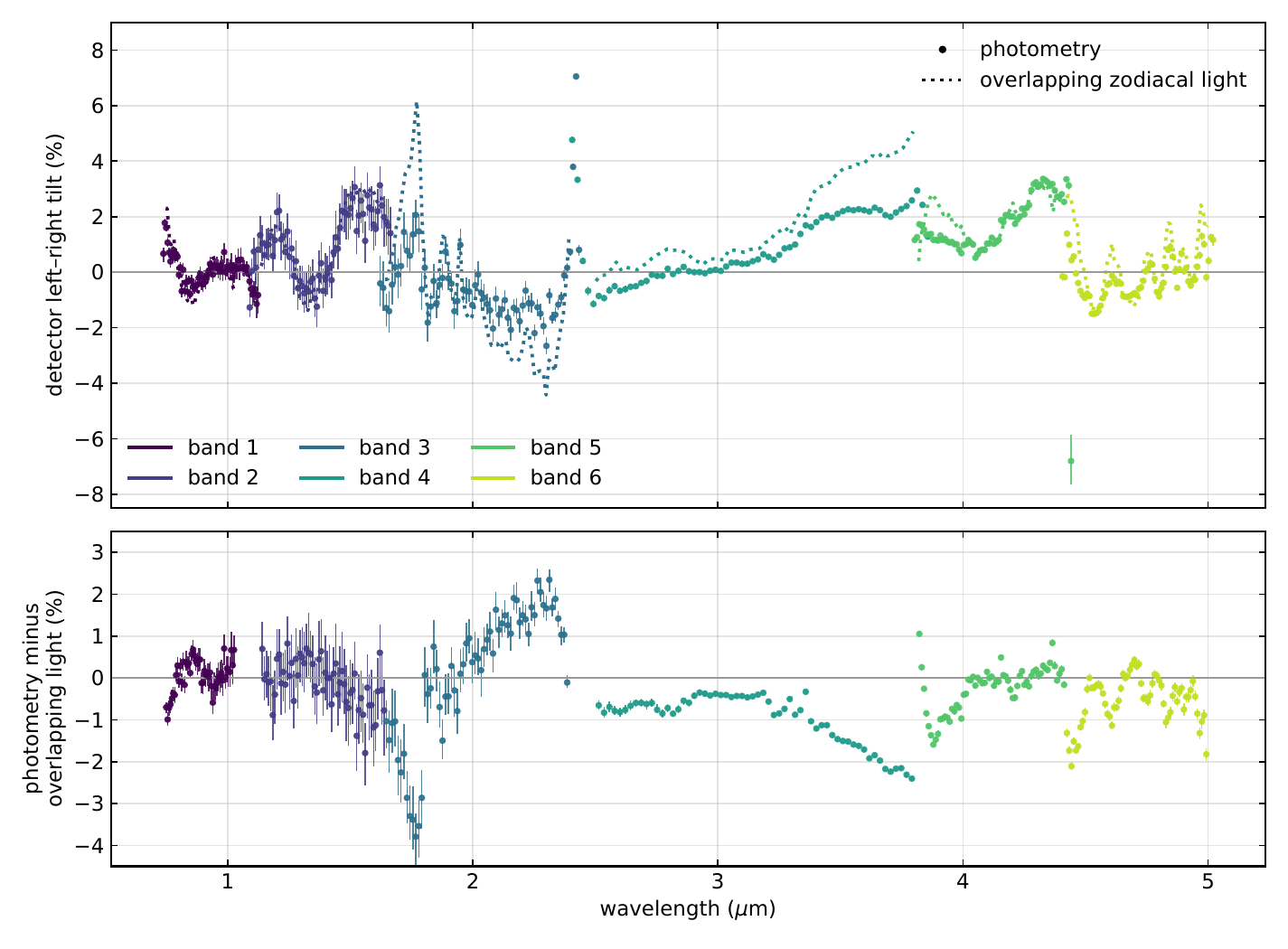}
\caption{Top: detector left--right tilt against wavelength from photometry (points, linear model with $95\%$ limits) and from the overlapping zodiacal light (dotted, as in Figure~\ref{fig:tilt_overlap}). At the dichroic edge near $2.42\,\mu$m, where the pairs have no measurement, the photometry rises to $+3$ to $+7\%$. Bottom: photometry minus the overlapping zodiacal light, the tilt left after the correction, in the bins where the pairs measure.}
\label{fig:star_tilt}
\end{figure*}

\begin{deluxetable*}{llcc}
\tabletypesize{\footnotesize}
\tablecaption{Flatfield error budget, separated into the spectral error in $R_k$ and the relative flatfield error in $f_{ij,k}$. Amplitudes are fractional, per pixel unless noted, and quoted as the range over the six bands. The last column gives the section where each term is measured. The time variation row is the change beyond noise of a typical 30-day solution from the full year, outside the two Galactic bulge crossings, and does not apply to the full-year products. Table~\ref{tab:total_error} combines the independent terms into one error per band.\label{tab:error_budget}}
\tablehead{\colhead{} & \colhead{Term} & \colhead{Amplitude} & \colhead{Section}}
\startdata
\multicolumn{4}{l}{\emph{Spectral (channel-to-channel)}} \\
& Photometric calibration, absolute accuracy in most channels \citep{Ashby2026} & $\le2\%$ & \ref{sec:spectrum_filter} \\
& Spectral leakage limit, $510$ bin production grid & $0.15$--$0.7\%$ & \ref{sec:onsky_channels} \\
& Zodiacal estimator, channel-to-channel scatter & $\le0.01\%$ & \ref{sec:sim_unity} \\
\hline
\multicolumn{4}{l}{\emph{Relative flatfield, statistical (first year)}} \\
& Flatfield, $A_N/\sqrt{N_\mathrm{exp}}$ with $A_N=30$--$63\%$ & $0.11$--$0.25\%$ & \ref{sec:onsky_uncertainty} \\
& Flatfield, after averaging a $256$ pixel box ($\ell\simeq400$) & $0.0037$--$0.015\%$ & \ref{sec:onsky_uncertainty} \\
\hline
\multicolumn{4}{l}{\emph{Relative flatfield, systematic}} \\
& Estimator alone, noiseless, idealized / realistic input & $0.03$--$0.07\%$ / $0.04$--$0.10\%$ & \ref{sec:sim_unity} \\
& Estimator alone, noiseless realistic input, $256$ pixel box & $0.019$--$0.059\%$ & \ref{sec:sim_noise} \\
& Realistic input with noise, full depth & \FDNOISE & \ref{sec:sim_noise} \\
& Sky-dependent (DGL, source residuals, airglow), jackknife splits, $64$ pixel box & $0.04$--$0.10\%$ & \ref{sec:onsky_jackknife} \\
\hline
\multicolumn{4}{l}{\emph{Coherent modes}} \\
& Residual quadratic FOV term, edge to center & $0.07$--$0.13\%$ & \ref{sec:sim_unity} \\
& Tilt after the correction, edge to edge / per-pixel rms & \tiltbound\ / $0.02$--$0.14\%$ & \ref{sec:onsky_tilt} \\
& Dark current bias of the tilt, edge to edge / per-pixel rms & $0.1$--$0.5\%$ / $0.03$--$0.18\%$ & \ref{sec:onsky_tilt} \\
& Photometry minus pair tilt, band median / bin scatter & $\le0.8\%$ / $0.4$--$1.6\%$ & \ref{sec:abscal_check} \\
& Jackknife ratio $J$ per pixel (2$\sigma$ limit $1.18$) & $0.82$--$1.14$ & \ref{sec:onsky_jackknife} \\
\hline
\multicolumn{4}{l}{\emph{Time variation limit}} \\
& Difference of a 30-day period from the full year & $0.10$--$0.15\%$ & \ref{sec:onsky_stability} \\
\enddata
\end{deluxetable*}

\begin{deluxetable*}{lcc}
\tabletypesize{\footnotesize}
\tablecolumns{3}
\tablecaption{Dark current error budget. Amplitudes are per pixel and quoted as the range over the six bands. Table~\ref{tab:total_error} gives one error per band.\label{tab:dark_budget}}
\tablehead{\colhead{Term} & \colhead{Amplitude ($10^{-3}\,\es$)} & \colhead{Section}}
\startdata
\multicolumn{3}{l}{\emph{Statistical (first year)}} \\
\quad Dark current & $1.8$--$2.7$ & \ref{sec:onsky_uncertainty} \\
\hline
\multicolumn{3}{l}{\emph{Simulations}} \\
\quad Noiseless, idealized / realistic input & $0.03$--$0.17$ / $0.09$--$0.29$ & \ref{sec:sim_unity} \\
\quad Realistic input with noise, full depth & $1.7$--$2.3$ & \ref{sec:sim_noise} \\
\hline
\multicolumn{3}{l}{\emph{Per-bin level and line}} \\
\quad Line set to zero, Bands~1--2 (level) & $\approx10$ & \ref{app:darkline} \\
\quad Laboratory line, Bands~3, 5, 6 (structure) & $0.1$--$1.5$ & \ref{app:darkline} \\
\quad Line of the cycles minus laboratory line, Band~4 & $\approx8$ & \ref{app:darkline} \\
\hline
\multicolumn{3}{l}{\emph{Localized}} \\
\quad He\,\textsc{i} line, outermost $60$ rows of Band~2 & $4.2$ & \ref{sec:onsky_dark} \\
\quad He\,\textsc{i} template noise, line window of Bands~1--2 & $1.3$--$1.7$ & \ref{sec:airglow} \\
\quad Edge rows, Band~5 & $\le19$ & \ref{sec:onsky_dark} \\
\hline
\multicolumn{3}{l}{\emph{Consistency}} \\
\quad Leakage from the flatfield structure & $0.11$--$0.34$ & \ref{sec:sim_unity} \\
\quad Left after three dark current cycles & $0.10$--$0.24$ & \ref{sec:onsky_leak} \\
\quad Jackknife ratio $J$, all splits (unitless) & $0.80$--$1.09$ & \ref{sec:onsky_jackknife} \\
\enddata
\end{deluxetable*}

\subsection{Photometry verification}
\label{sec:abscal_check}

Photometry of high signal-to-noise stars gives a check of the tilt that is independent of the zodiacal light, because a star measured at different places on the array carries the gain at each place.
It also sets the absolute calibration of each wavelength bin, through the star based gain factor in $R_k$ (Equation~\ref{eq:abs_FF}) from the photometric calibration \citep{Ashby2026}, and here it tests the left--right gain within each bin.
The check uses the first-year photometry of the astrometric calibration sources in the two SPHEREx deep fields near the ecliptic poles, which the survey observes many times at different positions on the array.
The astrometric calibration sources are preselected to be relatively isolated from bright neighbors and to have high signal-to-noise (Y.~Yang et al., in preparation).
Over the first year, $6.1\times10^5$ of these sources in the deep fields have at least $100$ measurements each, $5.9\times10^8$ measurements in total.
Each measurement is compared with the mean spectrum of its source, and after $5\sigma$ clipping the fractional difference is recorded against the column position of the measurement.
In each of $68$ wavelength bins per band, a straight line and a third-order polynomial as functions of column index are fitted separately to these differences, weighted by their errors, and the left--right tilt is the change of the fitted curve from the left to the right edge of the array.
In Bands~1 to~3 the two individual fits give the same tilt within their $95\%$ intervals of $\pm0.3$ to $\pm0.7\%$, so the gain changes linearly across the array within these limits.
In Bands~4 to~6, with intervals of $\pm0.06$ to $\pm0.11\%$, the third-order fit gives a tilt smaller by $0.1$ to $0.4\%$, a small curvature of the gain across the array that the linear tilt correction does not remove.

Figure~\ref{fig:star_tilt} compares the detector tilt from the photometry with the measurement from overlapping zodiacal light, and its bottom panel shows their difference.
The two follow the same shape with wavelength in every band, with band medians that differ by $-0.8$ to $+0.6\%$ and a scatter of $0.4$ to $0.6\%$ over the bins, $1.6\%$ in Band~3, where the pair tilt swings about twice as far as the photometry.
In Bands~4 to~6 these differences are larger than the statistical intervals of the photometry.

\subsection{Error budget}
\label{sec:error_budget}

The absolute flatfield factorizes as $G_{ij,k}=R_k f_{ij,k}$, so its error separates into a spectral term in $R_k$ and a relative flatfield term in $f_{ij,k}$.
The spectral term is the error of the overall gain of each spectral channel, which the photometric calibration sets from stars \citep{Ashby2026} and which is common to all pixels of that channel, so it affects spectra and photometric colors and does not average down over pixels.
The relative flatfield term, which the zodiacal estimator delivers, divides into a statistical part, which falls as $N_\mathrm{exp}^{-1/2}$ per pixel, and systematic parts that do not.

We use the different tests to assess the error against the true flatfield.
The interleaved halves cancel any bias that is a deterministic function of the sky and measure only the random part, a lower bound on the total error.
The zodiacal-only simulations have an exact input and bound the systematic error of the estimator itself on a model sky carrying neither DGL, nor airglow, nor source residuals.
The jackknife splits of the flight data measure the errors that differ with sky, epoch, or instrument state, including those from the DGL, airglow, and source residuals that the simulated sky does not contain.
The 30-day blocks limit a change of the flatfield in time.
The overlap of neighboring exposures measures the smooth left--right mode that the ensemble regression cannot constrain, and the comparison with photometry gives an estimate of the error of that measurement.

Table~\ref{tab:error_budget} gives a summary of these individual errors, with the statistical rows and the full-depth simulation rows measured at the depth of the delivered products and the coherent rows bounding individual modes, and Table~\ref{tab:dark_budget} gives the same summary for the dark current.
For measurements on single pixels the statistical error is the main error, and the systematic error of the estimator and the tilt uncertainty are smaller.
Analyses of diffuse emission average over many pixels, where the statistical error falls by about an order of magnitude or more, so the spectral term, the coherent modes, and the sky-dependent error become the main errors.
These are errors of the flatfield of a single exposure, and they do not translate directly into the error of an EBL map, where every sky position is observed in many overlapping exposures at different detector positions and orientations.
In such a map the pixel scale errors average down, while the averaging of detector fixed modes such as the left--right tilt and the quadratic FOV term depends on the survey geometry.
The spectral channel binning has already converged on the production grid, and further gains for diffuse emission analyses will come mainly from the absolute calibration, the tilt measurement, and the sky-dependent error.

\begin{deluxetable}{lcccccc}
\tabletypesize{\footnotesize}
\tablecolumns{7}
\tablecaption{Error of the delivered flatfield and dark current in each band, with independent terms combined in quadrature (Section~\ref{sec:error_budget}). The possible bias of the tilt from the dark current subtracted in the Level~2 exposures is not part of the sum, and the spectral term is not included.\label{tab:total_error}}
\tablehead{\colhead{} & \multicolumn{6}{c}{Band} \\ \colhead{} & \colhead{1} & \colhead{2} & \colhead{3} & \colhead{4} & \colhead{5} & \colhead{6}}
\startdata
\multicolumn{7}{l}{\emph{Flatfield (\%)}} \\
Per pixel & 0.13 & 0.13 & 0.18 & 0.24 & 0.28 & 0.22 \\
$256$ pixel box ($\ell\simeq400$) & 0.10 & 0.064 & 0.12 & 0.15 & 0.097 & 0.086 \\
Possible tilt bias (not in the sum) & 0.03 & 0.03 & 0.08 & 0.08 & 0.18 & 0.15 \\
\hline
\multicolumn{7}{l}{\emph{Dark current ($10^{-3}\,\es$)}} \\
Per pixel & 2.3 & 2.6 & 2.6 & 2.7 & 1.8 & 2.1 \\
\enddata
\end{deluxetable}

Table~\ref{tab:total_error} gives the error of the delivered flatfield and dark current in each band, formed by combining independent terms in quadrature (square root of the sum of their squares).
For the flatfield these terms are the statistical error of Table~\ref{tab:covariance}, the systematic error of the estimator from the noiseless dataset with the realistic input (Table~\ref{tab:sim_bands} per pixel and Figure~\ref{fig:cov_inj} after averaging a $256$ pixel box), and the uncertainty of the tilt correction as an rms over the array (edge-to-edge value divided by $\sqrt{12}$), which is the same at both scales.
After averaging a $256$ pixel box the sum also includes the sky-dependent error of the jackknife splits, measured after averaging $64$ pixel boxes and carried unchanged to the $256$ pixel box, where the same splits give $0.8$ to $1.1$ times this value.
The error of the noiseless dataset already contains the quadratic FOV term, $0.02$ to $0.04\%$ rms, so that term is not added again.
We list the possible bias of the tilt from the dark current of the Level~2 exposures separately and do not add it, because the bin-by-bin difference between photometry and the pair tilt shows no relation to it (Section~\ref{sec:onsky_tilt}).
The sky-dependent error is not added per pixel, where the splits agree within noise, and the comparison with photometry is a test of the tilt correction and is not added either.
The flatfield error per pixel, $0.13$ to $0.28\%$, is below the $1\%$ per pixel required for the galaxy photometry of the cosmology survey.
For the dark current the error per pixel is the statistical error, because the systematic error of the estimator is negligible and raises it by at most about $1\%$ when added in quadrature.
The localized terms of Table~\ref{tab:dark_budget}, in the He\,\textsc{i} line window of Bands~1 and~2 and in the edge rows of Band~5, apply only to those pixels and are not included.
It describes the structure about the level and straight line in column of each wavelength bin, which are set from the laboratory dark current or by convention (Table~\ref{tab:dark_budget}) and are not errors to add.

To express the coherent terms in sky brightness we multiply them by the median zodiacal model layer of the selected exposures, about $760$, $550$, $270$, $130$, $170$, and $310\,\mathrm{nW\,m^{-2}\,sr^{-1}}$ in Bands~1 to~6.
At this brightness a coherent flatfield error of $10^{-3}$ is $0.13$ to $0.76\,\mathrm{nW\,m^{-2}\,sr^{-1}}$.
As an rms over the array, the tilt uncertainty is $0.10$ to $0.32\,\mathrm{nW\,m^{-2}\,sr^{-1}}$, the possible dark current bias of the tilt $0.10$ to $0.45$, the quadratic FOV term $0.04$ to $0.17$, the $256$ pixel systematic error of the estimator, which includes the quadratic term, $0.05$ to $0.23$, and the sky-dependent error of the jackknife splits $0.05$ to $0.64$.
The tilt uncertainty exceeds $10^{-3}$ in Band~4, the possible bias in Bands~5 and~6, and the sky-dependent error in Band~3, and the other values are $2$ to $8\times10^{-4}$.
The tilt, its possible bias, and the quadratic term have fixed shapes on the detector (a straight line or a parabola in column), so an EBL analysis needs to fit their amplitudes in each wavelength bin, while the rest of the $256$ pixel error has no known shape and needs to be carried as an error.
The next step is the full propagation of these terms through the survey pointing into sky maps and their power spectrum.

\section{Conclusions}
\label{sec:conclusion}

The SPHEREx flatfield pipeline delivers the relative flatfield and dark current of every pixel for the first-year survey, with their error budgets.
The delivered flatfield has a total error of typically $0.2\%$ per pixel and $0.1\%$ after averaging $256$ pixel ($26'$) boxes, and the dark current an error of typically $2.5\times10^{-3}\,\es$ per pixel, with the value for each band in Table~\ref{tab:total_error}.
They are the slope and intercept of a per-pixel regression of the source-masked signal against each exposure's own smooth zodiacal brightness, iterated to keep the two separate, with no dithering, no repeated stars, and no sky model, and the method works on a spectral imager whose wavelength changes across the array.
A later SPHEREx data release will use them in place of the earlier version in DR1, and that version differs from them mainly in being made from fewer exposures and in lacking the tilt correction.

The statistical error of the flatfield from interleaved halves is $0.11$ to $0.25\%$ per pixel, below the $0.5\%$ stellar flatfield of the Sloan Digital Sky Survey ubercalibration \citep{Padmanabhan2008}, and $0.0037$ to $0.015\%$ after averaging a $256$ pixel box.
It is comparable at the per-pixel level to that of the Spitzer IRAC flatfields made from zodiacal light \citep{Fazio2004, IRACHandbook}.
Simulations with an exactly known input give a systematic error of the method of $0.03$ to $0.10\%$ per pixel and $0.019$ to $0.059\%$ after averaging a $256$ pixel box.
Jackknife splits of the flight data agree within noise per pixel and show a sky-dependent error of $0.04$ to $0.10\%$ after averaging $64$ pixel boxes.
The left--right tilt correction, measured from overlapping zodiacal light and checked with photometry, has an uncertainty of \tiltboundtxt\ from edge to edge, or $0.02$ to $0.14\%$ rms at every scale, and a possible bias of up to $0.5\%$ from the dark current subtracted in the Level~2 exposures, listed separately.
In quadrature these terms give a flatfield error of $0.13$ to $0.28\%$ per pixel, mostly statistical, and $0.06$ to $0.15\%$ after averaging a $256$ pixel box, mostly systematic (Table~\ref{tab:total_error}).
In every band the per-pixel error is below the $1\%$ per pixel required for the galaxy photometry of the cosmology survey.
After averaging a $256$ pixel box, the SPHEREx flatfield error is below the $0.5\%$ rms that stellar photometry finds for the infrared sky flats of the Hubble Wide Field Camera~3 \citep{Pirzkal2011}.

The dark current error is the statistical error, $1.8$ to $2.7\times10^{-3}\,\es$ per pixel, to which the systematic error from the simulations adds at most about $1\%$.
It applies to the structure about the level and straight line in column of each wavelength bin, which are set from the laboratory dark current or by convention.
The dark current is $6$ to $14\%$ of the typical zodiacal light background in Bands~4 to~6 and below $0.4\%$ in Bands~1 to~3.
The error in our dark current is $0.2$ to $0.5\%$ of the background per pixel.
Flatfields from 30-day blocks show no significant change in time and limit a linear drift at the $64$ pixel scale to $0.06$ to $0.15\%$ per year.

The method uses only the survey exposures, so it can be rerun as the survey continues.
By the end of the two-year survey there will be about twice as many exposures, so the statistical error, the main error per pixel, will fall by a factor of about $\sqrt2$, to $0.08$ to $0.18\%$.
That is comparable to the systematic part of the per-pixel error, $0.05$ to $0.17\%$ with the tilt uncertainty (Section~\ref{sec:error_budget}), and smaller than it in Band~4.
After averaging a $256$ pixel box the error is already mostly systematic, and more exposures reduce it little.
The regression cannot measure the smooth left--right gain tilt, because the survey keeps the Sun on the same side of the array, and any survey with this geometry needs an independent tilt measurement such as the overlapping exposures used here.

The flatfield and dark current are distributed through the NASA/IPAC Infrared Science Archive (IRSA) with the SPHEREx data products of the release that uses them, together with a note that gives the version and summarizes the key numbers of this paper.

\begin{acknowledgements}
We acknowledge support from the \spherex\ project under a contract from the NASA/Goddard Space Flight Center to the California Institute of Technology.

Part of the research described in this paper was carried out at the Jet Propulsion Laboratory, California Institute of Technology, under a contract with the National Aeronautics and Space Administration (80NM0018D0004).

The authors acknowledge the Texas Advanced Computing Center (TACC) at The University of Texas at Austin for providing computational resources that have contributed to the research results reported within this paper.

We used Claude (Anthropic) to edit parts of the text and the plotting code. The authors checked all text, code, figures, and references and take full responsibility for the content.
\end{acknowledgements}

\software{Astropy \citep{Astropy2013, Astropy2018, Astropy2022}, Matplotlib \citep{Hunter2007}, NumPy \citep{Harris2020}, SciPy \citep{Virtanen2020}}

\appendix

\section{Dark current iteration}
\label{app:dark}

\subsection{Line and level in each wavelength bin}
\label{app:darkline}

In the iteration described in Section~\ref{sec:dark_current} each cycle subtracts the latest full dark current estimate from every exposure, and the brightness estimate absorbs the straight line in column of that estimate within each bin, so the line does not change the fit.
For the delivered dark current in every band except Band~4, the straight line of each bin is removed from each of the four intercepts (first pass and three cycles) before they are summed and is then set separately.

In Bands~3, 5, and~6 the line of each bin $k$ is taken from the preflight laboratory dark current with Equation~\ref{eq:dark_restore}.
The flatfield $f^{\rm cal}$ in that equation has the measured structure of each band, is taken from the flight calibration, and is normalized to unit median over the valid pixels of the bin.
The brightness estimate takes up the line of a bin in proportion to the response of each pixel, which gives the correction the shape of the flatfield.
Using the regression flatfield in place of $f^{\rm cal}$ changes the result by a scatter of $0.03$ to $0.65\times10^{-3}\,\es$, at most about a third of the statistical error of the dark current.
Valid pixels pass the coverage cut of Table~\ref{tab:rec_pars}, have a defined sky solution, laboratory dark current, and flatfield, and are not flatfield outliers.
The line $L_k$ is fitted to these pixels with the same clipped fit as the brightness estimate.
The flatfield varies across the bin, so the line fitted to the correction shaped by the flatfield is not exactly the line that was added, and the update is repeated a few times per bin until the line of $D^{\rm restored}$ matches that of $D^{\rm lab}$.
The correction is applied to every pixel of the bin, apart from a few hot pixels in the outermost three bins of each band, which keep their value before the correction.

In Bands~1 and~2 the line of each bin, including its level, is set to zero, which raises the level of each bin by about $1\times10^{-2}\,\es$ above that of the summed intercepts.
In Band~4 the laboratory dark current has an arched profile across each bin and many hot pixels, which move its fitted line from bin to bin by about $8\times10^{-3}\,\es$, so the line of the cycles is kept there and only the median of each bin is matched to the laboratory value, with the median in place of $L_k$ in Equation~\ref{eq:dark_restore}.
In Bands~1 to~3, 5, and~6, setting the line from the laboratory dark current or to zero removes the change of $1.8$ to $3.4\times10^{-3}\,\es$ between the left and right halves of each bin that the cycles had built up.
In Bands~3, 5, and~6 the correction also changes the pixel-to-pixel structure of the on-sky solution through the shape of the flatfield, by a scatter of $0.1$ to $1.5\times10^{-3}\,\es$ in proportion to the laboratory level of the bin.
The restored line carries the accuracy of the laboratory measurement and of its transfer to the flight operating conditions of temperature, bias, and integration scheme.

\subsection{Leakage between flatfield and dark current by cycle}
\label{app:leak}

On the flight data the change from one cycle of Equation~\ref{eq:dark_iter} to the next falls from $0.12$ to $0.53\%$ per pixel in the first cycle to $0.008$ to $0.06\%$ in the third for the flatfield, and from $2.6$ to $4.0\times10^{-3}\,\es$ to $0.20$ to $0.49\times10^{-3}\,\es$ for the dark current after the straight line of each bin is removed, about a factor of three per cycle.
Because each cycle removes about two thirds of what is left, the changes of successive cycles form a geometric series with ratio $1/3$.
The exchange after a single pass (Section~\ref{sec:onsky_leak}) is the sum of the whole series, $1/(1-1/3)=1.5$ times the change of the first cycle, and the exchange left after three cycles is the sum of the terms after the third, $(1/3)/(1-1/3)=0.5$ times the change of the third cycle.

\section{Comparison of spectral binnings}
\label{app:channels}

\begin{figure*}
\centering
\includegraphics[width=\textwidth]{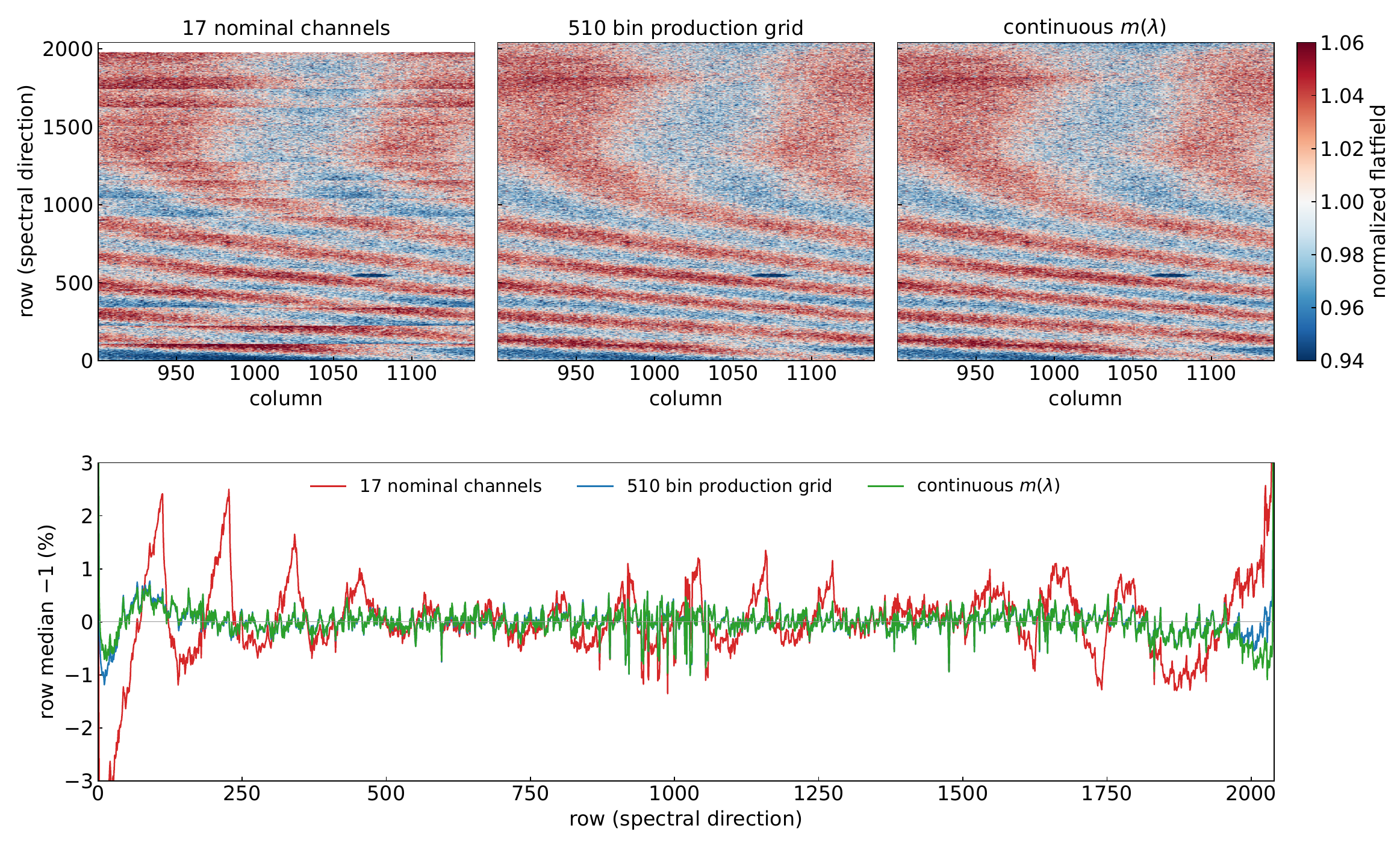}
\caption{Spectral channel binning of the absolute gain map of the flight calibration, Band~6. Top, a column range of the gain normalized by the $17$ spectral channels, the $510$ bin production grid, and the continuous $m(\lambda)$. The interference fringes come from the gap between the LVF and the detector and are real structure of the response, while the additional horizontal banding in the left panel is normalization leakage. Bottom, the row median profile along the spectral direction, which varies by $1$ to $2\%$ for the $17$ channel case, most strongly near the band edges, and by $0.2\%$ rms for the other two over the rows of Table~\ref{tab:chan_norm}.}
\label{fig:chan_norm}
\end{figure*}

We bin an absolute gain map $G_{ij}$ taken from the flight calibration, which carries the spectral dependence that the relative flatfield lacks, by the $17$ nominal spectral channels, by the $510$ uniform wavelength bins of the production grid, and by a continuous $m(\lambda)$ splined from the medians of $68$ subchannel bins and evaluated at each pixel's own band center wavelength.
With the $17$ channels the leakage shows as horizontal banding (Figure~\ref{fig:chan_norm}), and the channel grid also leaves the overlap corners and outermost pixels, $3.0\%$ of each band, unnormalized.
Either finer binning lowers the leakage in the interior by a factor of $13$ in Band~4 and $2.7$ in Band~6, and the largest improvements are at the band edges, where the response gradient is steepest (Table~\ref{tab:chan_norm}).
We use the $510$ bins for the production grid because they give the same result as the continuous form and are faster to compute.
The discontinuity at channel boundaries is at most $0.04\%$ in excess of the row to row difference elsewhere, so the improvement comes from removing the smooth trend within each channel.

\begin{deluxetable}{ccccccc}
\tabletypesize{\footnotesize}
\tablecolumns{7}
\tablecaption{Residual spectral leakage of the absolute gain map of the flight calibration for the $17$ nominal channels, the $510$ bin production grid, and the continuous $m(\lambda)$, measured as the rms of the row median profile about unity. The interior covers rows between $7$ and $93\%$ of the array height, and the band edges the outer $15\%$ of that span at each end.\label{tab:chan_norm}}
\tablehead{\colhead{} & \multicolumn{3}{c}{Interior (\%)} & \multicolumn{3}{c}{Band edges (\%)} \\
\colhead{Band} & \colhead{17 ch} & \colhead{510 bin} & \colhead{cont.} & \colhead{17 ch} & \colhead{510 bin} & \colhead{cont.}}
\startdata
1 & 0.291 & 0.198 & 0.201 & 0.367 & 0.202 & 0.207 \\
2 & 0.245 & 0.186 & 0.187 & 0.186 & 0.147 & 0.149 \\
3 & 0.946 & 0.619 & 0.623 & 1.210 & 0.706 & 0.712 \\
4 & 2.355 & 0.185 & 0.202 & 3.952 & 0.194 & 0.235 \\
5 & 0.216 & 0.195 & 0.197 & 0.193 & 0.164 & 0.164 \\
6 & 0.519 & 0.195 & 0.197 & 0.707 & 0.192 & 0.196 \\
\enddata
\end{deluxetable}

\clearpage
\bibliography{biblio}{}
\bibliographystyle{aasjournalv7}

\end{document}